\documentclass{aa}  
\usepackage{graphicx}
\usepackage{txfonts}
\usepackage{upquote} 
\usepackage[]{hyperref}
\usepackage{array}
\usepackage{placeins} 
\usepackage{amsmath,amssymb}
\hypersetup{
  colorlinks   = true, 
 urlcolor     = blue, 
 linkcolor    = blue, 
 citecolor   = blue 
}

\newcommand\gdr[1]{\gaia~DR#1}
\newcommand\gdrt[1]{\texttt{gaiadr#1}}

\newcommand{\gaia}{\emph{Gaia}\xspace}

\def\a0{\ensuremath{A_{\rm 0}}\xspace}

\newcommand{\typeOrb}{`Orbital'\xspace}
\newcommand{\typeOrbPC}{`OrbitalPoorlyConstrained'\xspace}
\newcommand{\typeOrbAlt}{`OrbitalAlternative'\xspace}
\newcommand{\typeOrbAltAccel}{`OrbitalAlternativeAcceleration'\xspace}
\newcommand{\typeOrbAltJerk}{`OrbitalAlternativeJerk'\xspace}
\newcommand{\typeOrbAltMult}{`OrbitalAlternativeMultiple'\xspace}

\newcommand{\typeoa}{`OrbitalAlternative`\xspace}
\newcommand{\typeoastar}{`OrbitalAlternative*`\xspace}

\newcommand{\nssSolutionType}{\texttt{nss\_solution\_type}\xspace}
\newcommand{\solutionType}{\texttt{solution\_type}\xspace}

\newcommand{\gs}{\texttt{gaia\_source}\xspace}
\newcommand{\ea}{\texttt{epoch\_astrometry}\xspace}
\newcommand{\nssTwoBodyOrbit}{\texttt{nss\_two\_body\_orbit}\xspace}
\newcommand{\nssMultipleOrbits}{\texttt{nss\_multiple\_orbits}\xspace}
\newcommand{\nssTwoBodyOrbitSupp}{\texttt{nss\_two\_body\_orbit\_supp}\xspace}
\newcommand{\nssMultipleOrbitsSupp}{\texttt{nss\_multiple\_orbits\_supp}\xspace}

\newcommand{\nssEpochFlags}{\texttt{nss\_epoch\_flags}\xspace}

\newcommand{\tid}{transit\_id\xspace}
\newcommand{\ccdpf}{ccd\_proc\_flags\xspace}
\newcommand{\mad}{$\sigma_\mathrm{MAD}$\xspace}

\begin{document} 

    \title{\gaia Data Release 4} 
   \subtitle{Astrometric orbit determination for exoplanet discovery}
   \titlerunning{Astrometric orbit determination for exoplanet discovery}
        
   \author{J. Sahlmann\inst{\ref{inst4}}\corrauth{Johannes.Sahlmann@esa.int}\orcidlink{0000-0001-9525-3673}    
   \and J.-B. Delisle\inst{\ref{inst1}}\orcidlink{0000-0001-5844-9888}
   \and B. Holl\inst{\ref{inst1},\ref{inst2}}\orcidlink{0000-0001-6220-3266}
   \and D. S\'egransan\inst{\ref{inst1}}\orcidlink{0000-0003-2355-8034}
   \and A. Sozzetti\inst{\ref{inst3}}\orcidlink{0000-0002-7504-365X}
   \and M. Pinamonti\inst{\ref{inst3}}\orcidlink{0000-0002-4445-1845}
   \and D. Barbato\inst{\ref{inst10}}\orcidlink{0009-0005-9862-2549}
   \and A. Barbieri\inst{\ref{inst12},\ref{inst1},\ref{inst10}}\orcidlink{0009-0004-8303-0076}
   \and C. Cantero\inst{\ref{inst1}}\orcidlink{0000-0003-2073-782X}
   \and M. Chritin\inst{\ref{inst1}}
   \and P. Giacobbe\inst{\ref{inst3}}\orcidlink{0000-0001-7034-7024}
   \and M.G. Lattanzi\inst{\ref{inst3}}\orcidlink{0000-0003-0429-7748}
   \and E. Licata\inst{\ref{inst3}}\orcidlink{0000-0002-5203-0135}
   \and F. Arenou\inst{\ref{inst5}}\orcidlink{0000-0003-2837-3899}
   \and A. Barbier\inst{\ref{inst6}}\orcidlink{0009-0004-0983-931X}
   \and P. Gavras\orcidlink{0000-0002-4383-4836}\inst{\ref{inst11}}
   \and G. Gracia-Abril\orcidlink{0009-0002-3537-2982}\inst{\ref{inst8},\ref{inst9}} 
   \and N. Leclerc\inst{\ref{inst5}}\orcidlink{0009-0001-5569-6098}
   \and D. Mohamed\inst{\ref{inst16}}
   \and A. Polidoro\inst{\ref{inst17}}
   \and J. Portell\inst{\ref{inst13},\ref{inst14},\ref{inst15}}\orcidlink{0000-0002-8886-8925}
   \and W. Roux\inst{\ref{inst6}}\orcidlink{0000-0002-7816-1950}
   \and G. Sadowski\inst{\ref{inst7}}\orcidlink{0000-0002-3411-1003}
   \and D. Teyssier\inst{\ref{inst4}}\orcidlink{0000-0002-6261-5292}
   }

    \institute{
    European Space Agency (ESA), European Space Astronomy Centre (ESAC), Camino Bajo del Castillo s/n, 28692 Villanueva de la Ca\~nada, Madrid, Spain\label{inst4}
    \and
    Department of Astronomy, University of Geneva, Chemin Pegasi 51, CH-1290 Versoix, Switzerland\label{inst1}
    \and 
    Department of Astronomy, University of Geneva, Ch. d'Ecogia 16, CH-1290 Versoix, Switzerland\label{inst2}
    \and 
    INAF - Osservatorio Astrofisico di Torino, Via Osservatorio 20, I-10025 Pino Torinese, Italy\label{inst3}
    \and
    INAF – Osservatorio Astronomico di Padova, Vicolo dell'Osservatorio 5, I-35122, Padova, Italy\label{inst10}
    \and 
    Department of Physics and Astronomy G. Galilei, University of Padova, Vicolo dell'Osservatorio 3, I-35122, Padova, Italy\label{inst12}
    \and
    GEPI, Observatoire de Paris, Université PSL, CNRS, 5 Place Jules Janssen, 92190 Meudon, France\label{inst5}
    \and
    CNES Centre Spatial de Toulouse, 18 avenue Edouard Belin, 31401 Toulouse Cedex 9, France\label{inst6}
    \and 
    Starion for European Space Agency (ESA), European Space Astronomy Centre (ESAC), Camino Bajo del Castillo s/n, 28692 Villanueva de la Ca\~nada, Madrid, Spain\label{inst11}
    \and 
    Institut d'Astronomie et d'Astrophysique, Universit\'e Libre de Bruxelles CP 226, Boulevard du Triomphe, 1050 Brussels, Belgium\label{inst7}
    \and
    \gaia DPAC Project Office, European Space Astronomy Centre (ESAC), Camino Bajo del Castillo s/n, 28692 Villanueva de la Ca\~nada, Madrid, Spain\label{inst8}
    \and 
    Astronomisches Rechen-Institut, Zentrum für Astronomie der Universität Heidelberg, Mönchhofstr.\ 12-14, 69120 Heidelberg, Germany\label{inst9}
    \and
    Thales Services Numeriques for CNES Centre Spatial de Toulouse, 18 avenue Edouard Belin, 31401 Toulouse Cedex 9, France\label{inst17}
    \and
    SII for CNES Centre Spatial de Toulouse, 18 avenue Edouard Belin, 31401 Toulouse Cedex 9, France\label{inst16}
    \and 
    Institut de Ciències del Cosmos (ICCUB), Universitat de Barcelona (UB), Martí i Franquès 1, 08028 Barcelona, Spain\label{inst13}
    \and
    Institut d’Estudis Espacials de Catalunya (IEEC), c. Esteve Terradas 1, 08860 Castelldefels, (Barcelona), Spain\label{inst14}
    \and
    Departament de Física Quàntica i Astrofísica (FQA), Universitat de Barcelona (UB), c. Martí i Franquès 1, 08028 Barcelona, Spain\label{inst15}
    }
    \authorrunning{Sahlmann et al.}

\date{Received 24 September 2026; accepted 7 November 2026}

\abstract
  {The first \gaia astrometric orbits describing the motions of stars orbited by extrasolar planets were published in \gdr{3}. These had been obtained by processing 34 months of \gaia data with an astrometric `exoplanet pipeline`. Here we present the \gdr{4} exoplanet pipeline that processed the first 66 months of \gaia data. It produced 150\,830 orbit solutions that are published across four tables in the \gdr{4} archive. Those contain mostly single-Keplerian orbits but also the only \gdr{4} astrometric solutions that identify unresolved triple systems, i.e.\ single-Keplerian orbits combined with accelerations or a second Keplerian.
  Roughly 1\,\% of these solutions correspond to systems with small mass functions compatible with exoplanet companions, which include the astrometric orbits of many stars with known giant exoplanets and new orbit discoveries that form the basis of the \gdr{4} exoplanet candidate catalogue. 
  With the astrometric time series for all sources published in \gdr{4}, this work lays the foundation for subsequent astrometric orbit exploration by the scientific community that will result in the first comprehensive census and population study of temperate giant exoplanets.
  }

    \keywords{
    astrometry 
    -- planets and satellites: detection
    -- (stars:) brown dwarfs
    -- (stars:) binaries: general  
    -- Catalogs
    }

   \maketitle
   \nolinenumbers

\section{Introduction \label{sec:intro}}
The \gaia mission's immense potential in the systematic discovery and characterisation of giant exoplanets within the Galaxy was recognised from the project's outset \citep{1994SPIE.2200..599L, Perryman:2001vn}. Today, three decades and thousands of exoplanet discoveries later, our knowledge of exoplanet demographics has expanded vastly, but the promise stands that \gaia will deliver the first comprehensive census of temperate giant exoplanets on the basis of the mission's unrivalled all-sky astrometry.

\gaia Data Release 3 (\gdr{3}; \citealt{GaiaCollaboration:2016aa,2023A&A...674A...1G}) gave us the first glimpses of the aforementioned promise, delivering dozens of astrometric orbits for known exoplanet systems \citep{2023A&A...674A..34G} and \gaia's first astrometric exoplanet discoveries \citep{2025AJ....169..107S,2026A&A...707A..67P}. \gdr{4} \citep{DR4-DPACP-297} is the mission's first principal data release and the first that can be measured against the pre-launch expectations in terms of exoplanet science. 

Here we describe the \gdr{4} processing pipeline dedicated to the astrometric orbit determination of stars with the purpose of enabling exoplanet discovery and orbital characterisation, referred to as the `exoplanet pipeline`. Other \gdr{4} publications deal with the scientific performance verification for exoplanets \citep{DR4-DPACP-248,DR4-DPACP-292} and those use the exoplanet pipeline outputs as published in \gdr{4} archive tables \citep{DR4-DPACP-209}. 

The evolution of the \gdr{4} exoplanet pipeline compared to its first incarnation used for \gdr{3} and described in \citet{2023A&A...674A..10H} is detailed below. Whereas for \gdr{3} there was one other pipeline devoted to astrometric binary stars \citep{2023A&A...674A...9H}, in \gdr{4} there are several. 
The `unresolved binary pipeline` is described in \citet{DR4-DPACP-216} and is the evolution of the \citet{2023A&A...674A...9H} approach, which is optimised for speed and can therefore be applied to a larger number of sources. It differs from the exoplanet pipeline in that it employs a grid search to identify periodicity, probes a smaller set of models including acceleration and single-Keplerian models, and was applied to $\sim$118 million stars out to 500 pc or $G<16.5$\,mag. A new counterpart is the `resolved binary pipeline` \citep{DR4-DPACP-299}, which deals with the treatment of spatially resolved pairs of sources. Finally, there is the `constrained exoplanet pipeline` \citep{DR4-DPACP-293}, which processed several hundred known exoplanet systems for which literature radial velocities (RVs) were used to impose constraints for the analysis of \gdr{4}'s astrometric time series. The purpose of the exoplanet pipeline is to enable a homogeneous exoplanet-orbit discovery survey based on the \gdr{4} astrometric time series.

\section{Pipeline inputs}
The selection of input sources for the exoplanet pipeline has three main drivers: astrophysical considerations; ensuring that specific groups of sources are processed; and practical constraints in terms of computing time. The latter prohibited the processing of all 2.8 billion \gaia sources, which would have made little sense in any case because most of those sources are too far away for astrometric exoplanet orbit detection. 
\subsection{Input target sample}
The largest subset of sources was defined as a volume-limited sample of \gaia sources located within $\sim$200 pc, a threshold that was chosen as a trade-off between the expected sensitivity to giant exoplanets and the required computation time.
This source list was determined by imposing a constraint of $\varpi + \sigma_\varpi > 5$\, mas on the parallax, $\varpi$, determined by the \gdr{4} core astrometry solution \citep{DR4-DPACP-208}.  
It was complemented by the list of $\sim$ 20\,000 sources that were processed for \gdr{3} \citep[][Sect.\ 5.2.1]{2023A&A...674A..10H}, which includes known exoplanet host stars regardless of distance. A dedicated list of possibly young stars targeted by direct-imaging exoplanet surveys \citep{2021A&A...651A..70D,2021A&A...646A.164J} was considered but had already been included through the volume-limited sample. The total number of unique sources in the combined list was 5\,798\,902. 

\subsection{Input data}
The input data consist of the astrometric time series for the selected source sample. These data correspond to the \ea data product released in \gdr{4} and were produced as part of the core astrometric processing described in \citet{DR4-DPACP-208}. In brief, they consist of the individual \gaia astrometric measurements in a tangent-plane projection relative to the reference position of a source. Those are given for every \gaia charge-coupled device (CCD) individually and are one-dimensional, i.e.\ the epoch astrometry is only determined in \gaia's along-scan direction \citep{GaiaCollaboration:2016aa}.

\subsubsection{Data filtering, outlier rejection, and combination}\label{sec:preprocessing}
In addition to the astrometric information, the \ea data contain a multitude of auxiliary data and metrics related to the underlying \gaia data and upstream processing. This information can be used to optimise the outcome of the processing. For \gdr{4}, all astrometric exoplanet and binary pipelines employed the same pre-processing that consisted of filtering and combining the input \ea.

An \ea record of a typical field-of-view (FoV) passage of a source contains ten individual measurements originating from the SkyMapper (SM) CCD and the nine Astrometric Field (AF1 -- AF9) CCDs. Every FoV passage is assigned a unique \tid identifier. The SM data are of lower spatial resolution and are generally not as well calibrated; hence, they were filtered out for the processing. Detailed information is available for every AF data record, for example the corresponding gate (i.e. the effective CCD integration time) and the CCD processing flags resulting from the centroid computation \citep{2026A&A...708A.174R}; these indicate saturation or other conditions potentially affecting the data quality (see \href{https://gea.esac.esa.int/archive/documentation/GDR4/Gaia_archive/chap_datamodel/sec_dm_astrometry/ssec_dm_epoch_astrometry.html\#ccd_proc_flags}{online documentation} \citep{2026gdr4.reptE..25A} concerning the \ccdpf field). 
Several filter conditions were defined and applied to remove sub-optimal data. A complete description can be found online\footnote{\url{https://gea.esac.esa.int/archive/documentation/GDR4/Data_analysis/chap_cu4nss/}} \citep[][Section 11.1.3.1 "Filtering and binning"]{2026gdr4.reptE..11A}, but the most relevant filters are listed below. 
\begin{itemize}
    \item Only use along-scan measurements. This is implicit because the \gdr{4} \ea does not contain the across-scan centroid determinations.
    \item Discard the SkyMapper data, i.e.\ the first entry in the array of ten measurements per FoV passage.
    \item Discard data taken before 29 November 2014, which correspond to $\sim$127 days since 25 July 2014. This filter removed $\sim$6\% of the full timespan and was motivated during pipeline testing when a modest increase in astrometric noise was noticed in data acquired during this period. However, it should have been removed during operations. We recommend that users disregard this filter and consider using the full available data timespan, similarly to what was done for the core astrometric solution \citep[][Sect.\ 2.2]{DR4-DPACP-208}.
    \item Allow only specific flag values given in the \ccdpf field, i.e.\ 0 and 8192. This removes centroids whose quality may be affected by saturation and other effects. For very bright stars, a specific setting is required; see Section \ref{sec:supplementary_run}.
\end{itemize}

After applying these fixed filters, a multi-stage and source-specific outlier rejection was applied. If a given \tid contains at least five valid centroid measurements, its median and median absolute deviation \mad were computed to discard any measurements deviating from the median by more than 3\mad. Any \tid with fewer than five measurements after filtering was discarded.

Finally, all CCD measurements corresponding to a single FoV passage were combined into a single measurement using a weighted mean operation, resulting in a mean position with associated uncertainty (see \href{https://gea.esac.esa.int/archive/documentation/GDR4/Data_analysis/chap_cu4nss/sec_cu4nss_intro/ssec_cu4nss_intro_preprocessing.html}{online documentation}). The advantages of this step are two-fold: first, the volume of measurements per source is reduced by about one order of magnitude, i.e.\ one FoV average instead of nine individual AF measurements, which speeds up computations significantly; second, the statistical properties of parameters used during processing improve. On the one hand, correlations of individual AF measurements are masked when averaging, which allows the fitted jitter term (see Sect. \ref{sec:jitter}) to capture mostly the unmodelled noise across all FoV passages. On the other hand, the analytic false-alarm-probability (FAP) estimation described in Sect.\ \ref{sec:algos} assumes quasi-regular sampling of the input data. While the input \ea is 'clumpy', the pre-processed and FoV-combined time series are much less so, leading to more robust FAP estimation. 

Because they are common to all astrometric, non-single star pipelines in \gdr{4}, the details and exact prescription of the filtering, rejection, and combination algorithms are described in the online documentation\footnote{\url{https://gea.esac.esa.int/archive/documentation/GDR4/Data_analysis/chap_cu4nss/sec_cu4nss_intro/ssec_cu4nss_intro_preprocessing.html}}. The list of CCD-level measurements in the input \ea that were used by the pipeline for published solutions can be reconstructed from the al\_ccd\_used boolean field given in the \nssEpochFlags product available in the \gaia archive via DataLink.

\subsubsection{Correction for perspective acceleration}
Similarly to \gdr{3} \citep{2023A&A...674A...9H}, the \ea data of sources with $\varpi>5$\,mas were corrected for the perspective acceleration when a radial-velocity estimate was available \citep[see also][]{2026gdr4.reptE..11A}. This correction was applied before the weighted-mean combination of individual CCD measurements described in the previous section. The archive tables resulting from the exoplanet pipeline contain fields that indicate when a correction was applied and which radial velocity was used; see Sect.\,\ref{sec:gacs}.

\subsubsection{Configuration for original run and supplementary run}\label{sec:supplementary_run}
Due to an error in the fixed observation filters that were applied for the original pipeline run, essentially all observations for stars brighter than $G<5.7$ were filtered out, and no orbital solutions could be produced for those $\sim$3400 stars. Instead of allowing the \ccdpf values of 9024 and 9040 for AF1 and 832 for AF2-AF9 for CCD gate 4, corresponding to the shortest possible exposure time and therefore applicable for the brightest stars, these values were erroneously allowed for CCD gate 0. The effect was that all observations of stars with $G<5.7$ were discarded, whereas some observations of stars with magnitudes of $G\simeq11-12$ were not filtered out.

To allow for the recovery of the very bright star solutions, an additional pipeline run, designated a `supplementary run`, was performed with the intended filter configuration, yielding orbits for very bright stars. As a consequence, there are four tables that contain solutions from the astrometric exoplanet pipeline, namely \nssTwoBodyOrbit and \nssMultipleOrbits from the original run and \nssTwoBodyOrbitSupp and \nssMultipleOrbitsSupp from the supplementary run, as described in Sect.\ \ref{sec:gacs}.

\section{Pipeline architecture}
The main algorithm of the exoplanet pipeline has evolved significantly compared to that of \gdr{3}. It now relies on analytical methods to probe a pre-defined set of models of increasing complexity, the `best` of which is selected based on the Bayesian information criterion (BIC). The published solutions are determined by a maximum-likelihood estimator.

\subsection{Models}
We used a similar approach to \citet{2023A&A...674A..10H} in terms of the astrometric modelling, but we expanded it with models that incorporate astrometric acceleration terms, scan-angle related terms, and two-Keplerian models. The input data for the exoplanet pipeline are the \gaia along-scan abscissa measurements, $w$, as given in the \ea centroid\_pos\_al field after pre-processing, as described in Sect.\ \ref{sec:preprocessing}. For a binary system, and neglecting all noise considerations, these data can be modelled by the combination of a single-source model, $w_\mathrm{ss}$, describing the standard astrometric motion of a source, and a Keplerian model, $w_\mathrm{k1}$, describing the motion of the photocentre about the system's barycentre.

\subsubsection{Single-source model}
The single-source model, $w_\mathrm{ss}$, that describes the standard astrometric motion can be written as 
\begin{equation}\label{eq:single_source_model}
w_\mathrm{ss} = ( \Delta\alpha^{\star} + \mu_{\alpha^\star} \, t ) \, \sin \psi + ( \Delta\delta + \mu_\delta \, t ) \, \cos \psi + \varpi \, f_\varpi, 
\end{equation}
where $\Delta\alpha^{\star}=\Delta\alpha \cos{\delta}$ and $\Delta\delta$ are small tangent-plane offsets in equatorial coordinates from the fixed reference point ($\alpha_0$, $\delta_0$, given by the core astrometric solution); $\mu_{\alpha^\star}$ and $\mu_\delta$ are proper motions in these coordinates; $t$ is time since the \gdr{4} reference epoch, J2017.5; $\varpi$ is the parallax; $f_\varpi$ is the parallax factor; and $\psi$ is the scan angle. 
The \gaia scan angle is defined as having a value of $\psi=0$ when the FoV is moving towards local north and $\psi=90\degr$ towards local east\footnote{\url{https://www.cosmos.esa.int/web/gaia/scanning-law-pointings}}.

\subsubsection{Acceleration and jerk terms}
Long-period companions, for example, can lead to quadratic or cubic deviations from the single-source model, which are modelled with acceleration ($\dot\mu_{\alpha^\star},\dot\mu_\delta$) and jerk
($\ddot\mu_{\alpha^\star},\ddot\mu_\delta$) terms, respectively. The parametrisation in the exoplanet pipeline is the same as in the equivalent modelling by the astrometric core solution:
\begin{equation}\label{eq:acceleration_model}
w_\mathrm{A2} = \frac{1}{2}\left[(t-T_\text{ep})^2-T_A^2\right] \, \left( \dot\mu_{\alpha^\star} \sin \psi + \dot\mu_\delta \cos \psi \right)
\end{equation}
and
\begin{equation}\label{eq:jerk_model}
w_\mathrm{A3} =   \frac{1}{6}\left[(t-T_\text{ep})^2-T_B^2\right](t-T_\text{ep}) \left( \ddot \mu_{\alpha^\star} \sin \psi + \ddot \mu_\delta \cos \psi \right),
\end{equation}
where $T_\text{ep}=2017.5$ is the \gdr{4} reference epoch and $T_A=1.5$ Julian years and $T_B=2.0$ Julian years are two constants, whose values were chosen to minimise correlations between adjusted model parameters \citep[][Section 6.2]{DR4-DPACP-208}.

\subsubsection{Keplerian motion}
The astrometric motion corresponding to the Keplerian orbit of a star around the system's barycentre generally has seven independent parameters. These
are the period, $P_j$; the epoch of periastron passage, $T_{0,j}$; the eccentricity, $e_j$; the inclination, $i_j$; the ascending node, $\Omega_j$; the argument of periastron, $\omega_j$; and the semi-major axis of the photocentre, $a_{0,j}$, where $j$ denotes the companion index and, for example,\ $j=2$ corresponds to the second companion in a triple system. 

The Thiele-Innes coefficients $A_j$, $B_j$, $F_j$, and $G_j$, which linearise part of the equations, are defined as
\begin{eqnarray}
A_j &=&  \ \ \, a_{0,j} \; (\cos \omega_j \cos \Omega_j - \sin \omega_j \sin \Omega_j \cos i_j)   \\
B_j &=&  \ \ \, a_{0,j} \; (\cos \omega_j \sin \Omega_j + \sin \omega_j \cos \Omega_j \cos i_j)  \\
F_j &=& -a_{0,j} \; (\sin \omega_j \cos \Omega_j + \cos \omega_j \sin \Omega_j \cos i_j)  \\
G_j &=&  -a_{0,j} \; (\sin \omega_j \sin \Omega_j - \cos \omega_j \cos \Omega_j \cos i_j) .
\label{eq:cu4nss_astrobin_orbital_ABFG}
\end{eqnarray}
The elliptical rectangular coordinates $X_j$ and $Y_j$ are functions of eccentric anomaly, $E_j$, and eccentricity, $e_j$: 
\begin{eqnarray}
E_j - e_j \sin E_j &=& \frac{2\pi}{P_j} (t-T_{0,j})\\
X_j &=& \cos E_j - e_j\\
Y_j &=& \sqrt{1-e_j^2} \sin E_j.
\end{eqnarray}
The single-Keplerian model can then be written as 
\begin{equation}\label{eq:k1_model}
w_\mathrm{K,j} = (B_j \, X_j + G_j \, Y_j) \sin \psi + (A_j \, X_j + F_j \, Y_j) \cos \psi.
\end{equation}

The non-linear parameters used in the fitting procedure were the frequency, $\nu_j=1/P_j$, in cycles per day; the eccentricity, $e_j$; and the mean anomaly at the reference epoch, $M_{\text{ep},j}$:
\begin{equation}\label{eq:mean_anomaly}
M_{\text{ep},j}=2\pi \,\nu_j\, (t_\text{ep}-T_{0,j}).
\end{equation}
This parametrisation was chosen because it improves the robustness of the fitting procedure and the resulting parameter uncertainty estimates for long-period companions.

\subsubsection{Scan-angle-related signals}
As shown in \citet{2023A&A...674A..25H}, \gaia scan-angle-related signals can be present in \gaia astrometric time series and be mistaken for orbital motion, for example for marginally resolved binary stars. The expected signatures, however, are predictable, and the presence of such signals can therefore be probed by including corresponding model terms and evaluating the impact of including or excluding them in the modelling \citep{2026gdr4.reptE..15A}. A scan-angle-related signal in the \gaia astrometric time series can be modelled as 
\begin{equation}\label{eq:scan_angle_model}
w_{\mathrm{H},m} = \sum_{\substack{k=3 \\ k\ \text{odd}}}^{m} \alpha_k \cos k \psi + \beta_k \sin k\psi, 
\end{equation}
where $m$ is the highest order of the odd scan-angle harmonic.

\subsection{List of probed models}
The list of 21 models that were evaluated is given in Table \ref{table:models}. All models include a jitter term, which is non-linear; see Sect.\ \ref{sec:jitter}. Every Keplerian model has three non-linear parameters, whereas all other models incorporate only linear parameters. The composite models in Table \ref{table:models} are linear combinations of the individual terms described in the previous sections. For example, the single Keplerian model (shorthand K1A0H0) for a binary system is
\begin{equation}\label{eq:abscissa1} 
\begin{split}
w^\mathrm{(K1A0H0)} =&\, w_\mathrm{ss} + w_\mathrm{K,1} \\
 =&\, ( \Delta\alpha^{\star} + \mu_{\alpha^\star} \, t ) \, \sin \psi + ( \Delta\delta + \mu_\delta \, t ) \, \cos \psi + \varpi \, f_\varpi \\
 &+\, (B_1 \, X_1 + G_1 \, Y_1) \sin \psi + (A_1 \, X_1 + F_1 \, Y_1) \cos \psi,
\end{split}\end{equation}
which has four non-linear parameters: three from the Keplerian model plus the jitter term.

\begin{table*}[ht!]
\caption{List of models evaluated by the exoplanet pipeline.}
\label{table:models}
\centering
\begin{tabular}{r l c c c c c c c c c}
\hline\hline
Nr. & Internal solution type & Shorthand & $w_\mathrm{ss}$ & $w_\mathrm{A2}$ & $w_\mathrm{A3}$ & $w_\mathrm{K,1}$ & $w_\mathrm{K,2}$ & $w_\mathrm{H3}$ & $w_\mathrm{H5}$ & $N_\text{param}$ \\
\hline
1 & SingleStar & K0A0H0 & x &  &  &  &  &  &  & 6\\
2 & SingleStarScanAngleK3 & K0A0H3 & x &  &  &  &  & x &  & 8\\
3 & SingleStarScanAngleK35 & K0A0H5 & x &  &  &  &  &  & x & 10\\
4 & Acceleration & K0A2H0 & x & x &  &  &  &  &  & 8\\
5 & AccelerationScanAngleK3 & K0A2H3 & x & x &  &  &  & x &  & 10\\
6 & AccelerationScanAngleK35 & K0A2H5 & x & x &  &  &  &  & x & 12\\
7 & Jerk & K0A3H0 & x & x & x &  &  &  &  & 10\\
8 & JerkScanAngleK3 & K0A3H3 & x & x & x &  &  & x &  & 12\\
9 & JerkScanAngleK35 & K0A3H5 & x & x & x &  &  &  & x & 14\\
10 & OrbitalAlternative & K1A0H0 & x &  &  & x &  &  &  & 13\\
11 & OrbitalAlternativeScanAngleK3 & K1A0H3 & x &  &  & x &  & x &  & 15\\
12 & OrbitalAlternativeScanAngleK35 & K1A0H5 & x &  &  & x &  &  & x & 17\\
13 & OrbitalAlternativeAcceleration & K1A2H0 & x & x &  & x &  &  &  & 15\\
14 & OrbitalAlternativeAccelerationScanAngleK3 & K1A2H3 & x & x &  & x &  & x &  & 17\\
15 & OrbitalAlternativeAccelerationScanAngleK35 & K1A2H5 & x & x &  & x &  &  & x & 19\\
16 & OrbitalAlternativeJerk & K1A3H0 & x & x & x & x &  &  &  & 17\\
17 & OrbitalAlternativeJerkScanAngleK3 & K1A3H3 & x & x & x & x &  & x &  & 19\\
18 & OrbitalAlternativeJerkScanAngleK35 & K1A3H5 & x & x & x & x &  &  & x & 21\\
19 & OrbitalAlternativeMultiple & K2A0H0 & x &  &  & x & x &  &  & 20\\
20 & OrbitalAlternativeMultipleScanAngleK3 & K2A0H3 & x &  &  & x & x & x &  & 22\\
21 & OrbitalAlternativeMultipleScanAngleK35 & K2A0H5 & x &  &  & x & x &  & x & 24\\
\hline
\end{tabular}
\tablefoot{The internal\_solution\_type names the model terms corresponding to the given shorthand name. The columns list the individual terms and an `x` marks all terms that are included in an additive manner. $N_\text{param}$ is the total number of free model parameters and always includes the jitter term.}
\end{table*}

Only four of the evaluated models are eligible to be exported as final solutions and therefore included in the archive table. These models are given in Table \ref{table:exported_models}.

\subsection{Algorithms}\label{sec:algos}
The main algorithm of the \gdr{4} exoplanet pipeline is the Java adaptation of the methods described in \citet{2022A&A...667A.172D} and implemented in the \texttt{kepmodel} Python package\footnote{\url{https://gitlab.unige.ch/delisle/kepmodel}}. Using the simplest case as an illustrative example, the single-source-model Eq.\ \ref{eq:single_source_model} was fitted to the data, followed by a linear periodogram; see top row of Fig.~\ref{fig:selection}. Assuming circular orbits, a pre-defined grid of orbital periods was scanned by performing the corresponding linear fit, while the single-source jitter value was adopted as fixed value. The probed periods ranged from 1--50\,000 d and were sampled with 50\,000 equidistant steps in frequency space. The periodogram power of a given period was evaluated from the normalised $\chi^2$ difference between the single-source and circular-orbit models \citep[][Sect.\ 4.2.1.]{2022A&A...667A.172D}. The corresponding false alarm probability (FAP), which is the probability of finding a peak of at least the same power when the input data are white noise, was computed analytically using an adaptation of the \citet{2008MNRAS.385.1279B} algorithm. While their analytical FAP formula was derived assuming quasi-regular sampling, \citet{2008MNRAS.385.1279B} showed that it also agrees with numerical FAP estimates when aliasing is strong, for example with `clumpy` time-series data. Systematic effects that introduce white noise were accounted for by fitting a jitter term, which is done before computing the periodogram. Systematics that introduce correlated noise over several FoV transits are mostly due to scan-angle-related signals. In these cases the FAP is rightfully low, because there is a periodic signal in the data, but it does not correspond to orbital motion. We dealt with these spurious signals with other methods such as model comparison and filtering out orbital solutions that change significantly in frequency when including scan-angle terms (Sect.\ \ref{sec:filtering}).

When a significant period had been identified, analytical estimates for all orbital elements of the Keplerian model (Eq. \ref{eq:k1_model}) were computed on the basis of Fourier decomposition of the signal, i.e.\ using the periodogram power at the fundamental frequency and its first harmonic. The final solution parameters were determined using a local maximum-likelihood fit with starting values determined from those estimates and analytical partial derivatives. The use of linearised equations and analytical formulae whenever possible makes this algorithm very efficient and fast.

\subsubsection{Jitter term}\label{sec:jitter}
To mitigate the undesirable effects of unmodelled signals and noise in the data, all model fits include a non-linear jitter parameter, $\sigma_\mathrm{jit}$, in addition to the parameters of the selected model. This jitter term is added in quadrature to the uncertainties of the along-scan abscissa after the pre-processing and median-average combination; see Eq.\ \ref{eq:totvariance}. The single Keplerian model, for example, therefore has 13 free parameters. The exoplanet pipeline does not make use of the transit unit weight error \citep[TUWE][]{DR4-DPACP-216}.

To reduce computation time, no jitter term was fitted during the periodogram computation. Instead, when computing the periodogram power over a predefined grid, a fixed jitter term was applied as determined in the preceding model fit, as shown in Fig.~\ref{fig:selection}; i.e.\ the $\hat\chi^2$ metric (Eq. \ref{eq:chi2_total}) is used to determine the periodogram power.

\subsection{Fit-quality metrics} 
Several metrics were used to evaluate individual models, select the most suitable ones, and analyse and interpret the results.      
If $\sigma_l$ is the formal uncertainty of an individual position as determined in the preprocessing step (Sect.\ \ref{sec:preprocessing}), where the $l$-subscript denotes the observation index, then the total variance includes the constant jitter term:
 \begin{equation}
\label{eq:totvariance}
\sigma_{l, \mathrm{total}}^2 = \sigma_l^2 + \sigma_\mathrm{jit}^2.
\end{equation}
For simplicity, we denote fit residuals as observed$-$computed ($O-C$). The $\chi^2$ metric was computed as
\begin{equation}
\label{eq:chi2}
\chi^2 = \sum_{l}{\frac{(O_l-C_l)^2}{\sigma_{l}^2}},
\end{equation}
and the $\chi^2$ variant that includes the jitter term is
\begin{equation}
\label{eq:chi2_total}
\hat\chi^2 = \sum_{l}{\frac{(O_l-C_l)^2}{\sigma_{l, \mathrm{total}}^2}}.
\end{equation}
The logarithm of the likelihood is expressed as
\begin{equation}
\ln \mathcal{L} = -0.5 \, \hat\chi^2  - \ln \mathcal{L}_0,
\label{eq.likelihood}
\end{equation}
where 
\begin{equation}
\ln \mathcal{L}_0 = \sum_l \ln  \sqrt{2\pi \,  \sigma_{l, \mathrm{total}}^2 }.
\label{eq:lnl0}
\end{equation}
The BIC \citep{1978AnSta...6..461S} is defined as
\begin{equation}
  \label{eq:BIC}
  \mathrm{BIC} = -2 \ln \mathcal{L} + k \ln n,
\end{equation}
where $k$ is the number of free parameters and $n$ is the number of measurements. An applicable \gaia-related discussion of using BIC and related methods for model comparison is given in \citet{Ranalli:2018aa}.

\subsection{Conditional sequence of model evaluation}
To increase efficiency, not all models in Table \ref{table:models} are evaluated for every source. Instead, the pipeline executes the standard single-source model first and then computes the corresponding periodogram. The acceleration, jerk, and single-Keplerian models were only evaluated if the FAP of the highest periodogram peak was below the $0.5$ threshold. The complete evaluation logic is represented in Fig.~\ref{fig:selection}.

The pipeline also checks whether a sufficient number of observations are available for a given source and model. A necessary requirement for a model to be fitted is that the number of visibility periods\footnote{A visibility period is a group of observations separated from other groups by at least four days.} of the source must be equal to or greater than the number of free model parameters ($N_\text{param}$ in Table~\ref{table:models}) plus two. If the necessary conditions were not met for all models, the model selection was applied to the reduced set of eligible models (see also Fig.~\ref{fig:selection}), or in the absence of eligible models the processing chain stopped for this source and the pipeline proceeded to the next source. 

An inspection of Fig.~\ref{fig:selection} also shows that there are several ways to arrive at the two-Keplerian model, for example after detecting a second significant periodogram peak in the single-Keplerian model or when detecting a significant periodogram peak in the single-Keplerian plus acceleration/jerk model.

\section{Pipeline implementation and execution}
As all operational pipelines of \gaia's Data Processing and Analysis Consortium (DPAC) that generated data products in the \gdr{4} archive, the exoplanet pipeline is implemented in the Java programming language \citep{DR4-DPACP-213}. Whereas the pipeline development can be performed by teams on their local infrastructures, the final operational pipeline run needed to be carried out in one of the DPAC processing centres --- in this case at the Toulouse Space Centre of the French Space Agency (CNES), referred to as DPCC \citep{Barbier2025GaiaOperations}\footnote{see \url{https://gea.esac.esa.int/archive/documentation/GDR4/Introduction/chap_cu0int/cu0int_sec_release_framework/cu0int_ssec_processing_configuration.html}}.

The main operational run completed on 19 November 2025 after an elapsed time of almost 32 hours. The pipeline produced 5\,798\,902 solution sets for as many sources, and all valid solutions of models that were evaluated for a given source were stored. The supplementary pipeline run completed on 4 April 2026.

\subsection{Model comparison and selection}\label{sec:selection}
The outputs of the exoplanet pipeline were further processed at DPCC by a second pipeline, the `combination pipeline`\footnote{For the unresolved binary pipeline,  for example, the solutions from the astrometric pipeline are used as input for a second pipeline that attempts a combined fit with radial-velocity orbit and/or photometric eclipse data; see \url{https://gea.esac.esa.int/archive/documentation/GDR4/Data_analysis/chap_cu4nss/sec_cu4nss_combined/}} \citep{DR4-DPACP-216}. As part of the exoplanet pipeline workflow, this step does not imply any combination but implements the selection of the `best` model by applying a set of selections based on the models' BIC values and a pre-defined set of eligible models.

All computed competing models, corresponding to the white and yellow thick-edged boxes in Fig.~\ref{fig:selection}, were first ordered by their BIC value (Eq.\ \ref{eq:BIC}), where lower BIC values correspond to `better` fits. Then the two-Keplerian models were separated from the rest, i.e.\ from the non-Keplerian and single-Keplerian models. When both model sets were not empty, the best models from the two sets were compared and the best model from the two-Keplerian set was accepted only if its BIC score was better by at least 20, i.e.\ there is an extra penalty for the two-Keplerian model to minimise false detections of this kind. When one of the sets was empty, the best BIC-ranked model was selected. 

The final step of the internal selection was to suppress the best solution in case its model was of non-Keplerian type, i.e.\ single star, acceleration, or jerk, as the minimum-complexity model for the exoplanet pipeline is of single-Keplerian type. This process resulted in 1\,959\,283 Keplerian solutions that were assigned a solution type of \typeoastar and retained.  

\subsection{Output filtering}\label{sec:filtering}
\begin{figure}[ht!]
\centering
\includegraphics[width=\hsize]{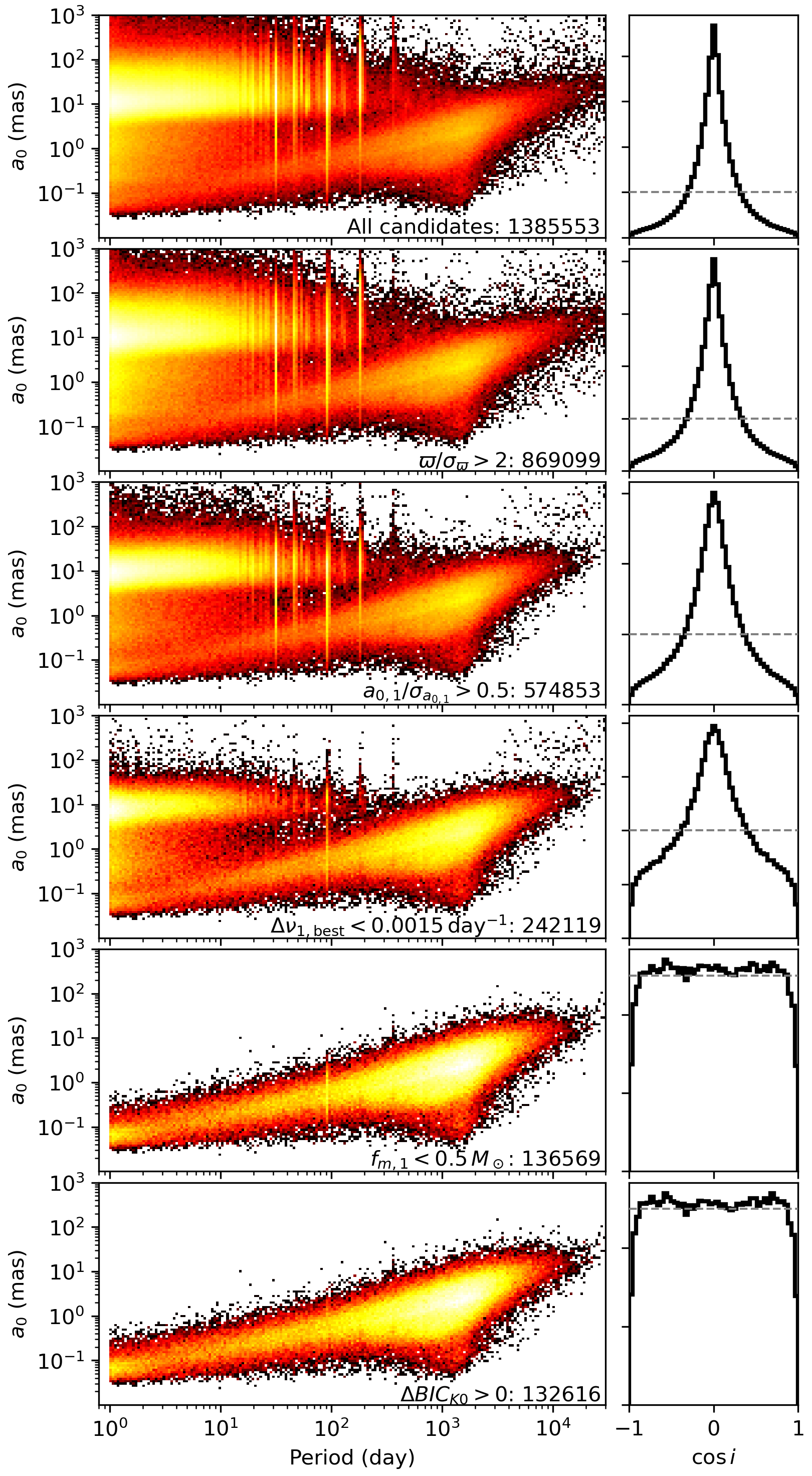}
  \caption{Illustration of solution filtering for single-Keplerian solutions of the original run. The left column shows density histograms of the semi-major axis as a function of orbital period. The right column shows the normalised histogram of $\cos{i}$, where the horizontal dashed line indicates the expected distribution of isotropic orbit orientations observed with a perfect instrument; see Sect.\ \ref{sec:cosi}. The top row shows the candidate solutions as described in Sect.\ \ref{sec:selection} and the second to sixth rows correspond to applying the filters 1.\ to 5.\ as described in Sect.\ \ref{sec:filtering}. The number in the bottom right of the left panels indicates the number of solutions. The bottom row corresponds to the published solutions; see Table \ref{tab:nss_solution_type_counts}.}
     \label{fig:filters}
\end{figure}

This list of eligible solutions is filtered in an offline process that ensures, for example,\ that the orbital parameters are valid. To remove many suspected spurious solutions, i.e.\ solutions where the algorithm did not detect any orbital motion of astrophysical origin but rather noise patterns that resemble orbital motion, these solutions were down-selected with the sequential filters listed below for the identified single-Keplerian solution ($j=1$), whose effects are illustrated in Fig.\ \ref{fig:filters}. We recall that the single-Keplerian solution with the score $\text{BIC}_1$ identified in the previous step for an individual source is the one with smallest BIC out of the available \typeOrbAlt, \typeOrbAltAccel, and \typeOrbAltJerk solutions. 

\begin{enumerate}
    \item $\varpi/\sigma_\varpi > 2$, which selects solutions based on parallax significance.
    \item $a_{0,1}/\sigma_{a_{0,1}} > 0.5$, which selects solutions based on semi-major-axis significance.
    \item $\Delta \nu_{1,\text{best}} = |1/P_1 - 1/P_{K1A*H3,\text{best}}| < 0.0015\,\text{day}^{-1}$, where `best` refers to the solution from the respective family with the lowest BIC. This selects solutions for which the orbital period is robust against the inclusion of scan-angle related model terms. Scan-angle-related signals typically appear at periods of $\lesssim 100$\,d \citep{2023A&A...674A..25H}, which is why this criterion was only designed to be effective for short-period orbits ($P\lesssim 600$\,d). Solutions with $\Delta \nu_{1,\text{best}}$ above the 
    threshold, set to about three cycles of frequency drift over the \gdr{4} timespan, indicate that the scan-angle terms lead to a noticeable change in the orbital parameters indicative of a spurious orbit solution.
    \item $f_{m,1} < 0.5 \, M_\sun$, where $f_m$ is the astrometric mass function in solar masses as described in \citet[][Eq.\ 13]{2023A&A...674A...9H}:
\begin{equation} \label{eq:fm}
    f_{m,j} = 365.25^2 \frac{a_{0,j}^3}{P_j^2 \varpi^3}. 
\end{equation} This selects systems with small astrometric mass functions.
    \item $\Delta BIC_{K0} = BIC_{K0A*H*} - BIC_1 > 0$, which compares the BIC of the identified Keplerian model to the best BIC of the non-Keplerian model family. 
    \end{enumerate}

As shown in Fig.\ \ref{fig:filters}, the subsequent application of filters 1.\ to 5.\ reduces the number of solutions by one order of magnitude and changes the distribution of solution parameters. The spurious short-period, large-amplitude solutions and the vertical banding that corresponds to scan-angle-related features are eliminated efficiently. What remains is a cleaned set of solutions spanning the full range of probed periods with a concentration of around 1000--2000 d.

Figure \ref{fig:fap} shows the periodogram FAP as a function of period. The main population of long-period solutions has very small FAP values, but there exists a small population of short-period orbits with higher FAP values.

For two-Keplerian solutions, additional constraints on the second Keplerian ($j=2$) parameters were imposed:

\begin{itemize}
    \item $a_{0,2}/\sigma_{a_{0,2}} > 0.5$
    \item $\Delta \nu_{2,\text{best}} = |1/P_{2} - 1/P_{K2A*H3, best}| < 0.0015\,\text{day}^{-1}$
    \item $f_{m,2} < 0.5 \, M_\sun$
    \item $\Delta BIC_{K1} = BIC_{K1A*H*} - BIC_2 > 0$, which compares the BIC of the two-Keplerian model to the best BIC of the single-Keplerian model family. 
\end{itemize} The resulting number of published multi-companion solutions is given in Table \ref{tab:nss_solution_type_counts}.

\subsection{Undesirable side-effect of filtering on $\Delta \nu_{1,best}$}\label{sec:dnu}
The filter on the frequency difference required the K1A3H3 model to have been evaluated, which translates into a requirement of a minimum number of 21 visibility periods being available. Solutions for sources with fewer visibility periods were discarded in this step, although there was no indication of them being spurious. 

A total of 300 solutions in the original run passed all other filters except this one, which we counted across all accepted model types. These contain potentially valid solutions, and the corresponding source identifiers are given in Table \ref{tab:source_ids}. As examples we mention the astrometric orbits of the very bright stars HD 59380, HD 169830, and HD 9770, which have known giant planets or binary companions but whose \typeoastar orbits were not published because of this issue. The effect of the $\Delta \nu_{1,best}$ filter is therefore that the published compilation of astrometric orbits from the exoplanet pipeline is incomplete.

\subsection{Generation of the archive tables}\label{sec:gacs}
The procedure described above was applied to the outputs of both the original and the supplementary run. In a post-processing operation executed at DPCC, the final solutions were fed into the \gaia Main DataBase \citep[MDB,][]{DR4-DPACP-213}.
The resulting tables were processed by the DPAC coordination unit for `catalogue access`, and internal column names, units, and so on\ were mapped to the archive table data model. 
The final data are available in the \gaia archive in the \gdrt{4}.\nssTwoBodyOrbit and \gdrt{4}.\nssMultipleOrbits tables for the original run and in the \gdrt{4}.\nssTwoBodyOrbitSupp and \gdrt{4}.\nssMultipleOrbitsSupp tables for the supplementary run. A solution from the supplementary run was only published if the original table does not contain a solution with the same \solutionType for the same source.
Table \ref{tab:nss_solution_type_counts} lists the number of solutions per type in these tables. Whereas the \nssTwoBodyOrbit tables also contain orbit solutions from different pipelines, for example spectroscopic binaries, the \nssMultipleOrbits tables contain results of the exoplanet pipeline only.

Table~\ref{tab:archiveTabFieldsDR4} lists the available fields for solutions with \nssSolutionType = \typeOrbAlt. The equivalent information for the \nssMultipleOrbits and \nssMultipleOrbitsSupp tables is available in the \href{https://gea.esac.esa.int/archive/documentation/GDR4/Gaia_archive/chap_datamodel/sec_dm_non--single_stars/ssec_dm_nss_multiple_orbits.html}{online documentation}.

\begin{table*}[ht!]
\caption{Number, $N$, of exoplanet pipeline solutions per \solutionType in the archive tables \nssTwoBodyOrbit, \nssTwoBodyOrbitSupp, \nssMultipleOrbits, and \nssMultipleOrbitsSupp.}
\centering                        
\label{tab:nss_solution_type_counts}
\begin{tabular}{llr}
\hline                                  
\hline                                  
table\_name & solution\_type & $N$ \\
\hline                                  
nss\_two\_body\_orbit & OrbitalAlternative & 132616 \\
nss\_multiple\_orbits & OrbitalAlternativeAcceleration & 8680 \\
nss\_multiple\_orbits & OrbitalAlternativeJerk & 4073 \\
nss\_multiple\_orbits & OrbitalAlternativeMultiple & 1065 \\
\hline
nss\_two\_body\_orbit\_supp & OrbitalAlternative & 3243 \\
nss\_multiple\_orbits\_supp & OrbitalAlternativeAcceleration & 732 \\
nss\_multiple\_orbits\_supp & OrbitalAlternativeJerk & 384 \\
nss\_multiple\_orbits\_supp & OrbitalAlternativeMultiple & 37 \\
\hline                                  
\end{tabular}
\end{table*}

The pipeline algorithm employs the Thiele--Innes parameters ($A$, $B$, $F$, and $G$), but for the user's convenience the 
Campbell orbital elements ($a_0$, $i$, $\omega$, and $\Omega$) and their correlations are given in the archive table as well. This is achieved by first determining the covariance matrix of the `native` Thiele--Innes parameters and then using the best-fit solution for the conversion to Campbell elements and their covariances. Depending on which parameter set is used for the interpretation of a given solution, the non-applicable part of the correlation matrix should be discarded with the help of the \texttt{bit\_index} field. In some cases some model parameters are poorly constrained and their variances were set to infinity by the algorithm. In the archive table these values were replaced by very large fixed values, as indicated by the \href{https://gea.esac.esa.int/archive/documentation/GDR4/Gaia_archive/chap_datamodel/sec_dm_non--single_stars/ssec_dm_nss_two_body_orbit.html#nss_two_body_orbit-flags}{\texttt{flags}} field.

\section{Results}
\begin{figure}[ht!]
\centering
\includegraphics[width=\hsize]{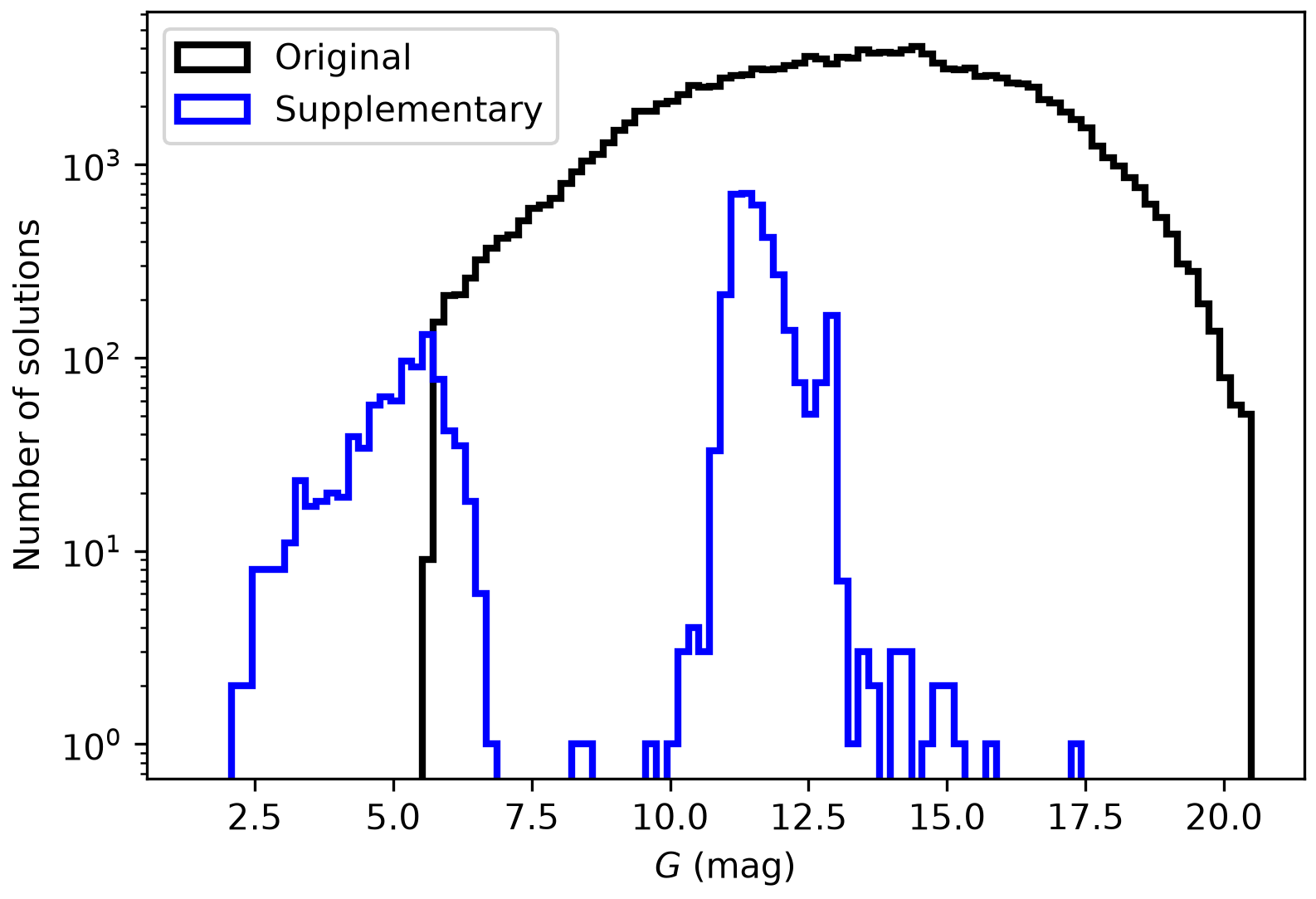}
\caption{Magnitude distribution of sources with solutions from the original (black) and supplementary (blue) runs.}
\label{fig:magnitudes}
\end{figure}

The magnitude distribution of sources with published solutions from the exoplanet pipeline is shown in Fig.\ \ref{fig:magnitudes}. The addition of the very-bright star orbits through the supplementary run is evident. Because of the change in the observation filter configuration, some solutions for fainter sources ($G\simeq10-13$) were added as well. Another consequence of the supplementary run is that 771 sources have two independent solutions with a different \solutionType. The four concerned tables therefore contain 150\,830 solutions for 150\,059 unique sources.

\begin{figure}[ht!]
\centering
\includegraphics[width=\hsize]{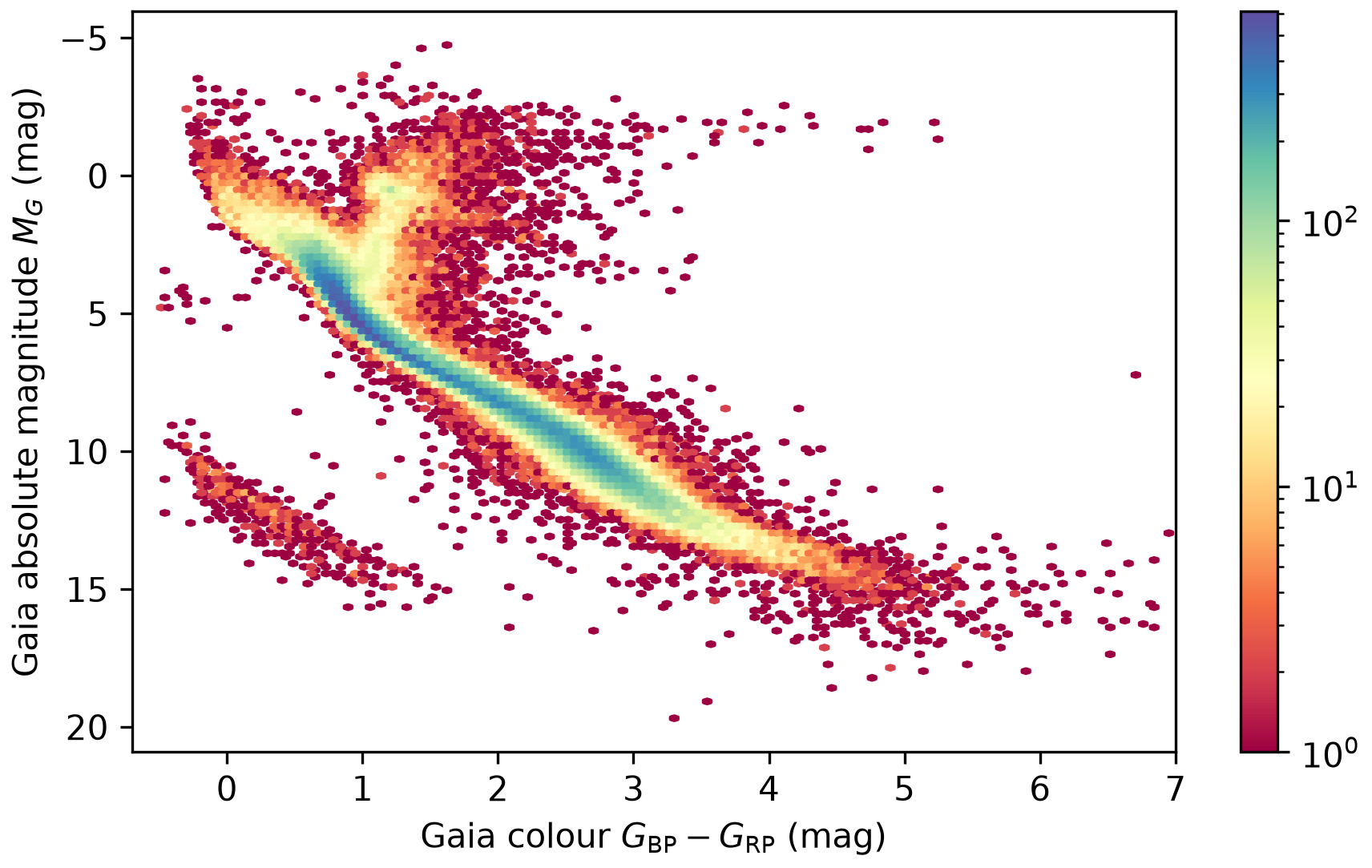}
\caption{Density histogram of absolute magnitude as a function of colour for sources with published solutions from the exoplanet pipeline and that have magnitude and colour information in the \gs table. The colour bar indicates the number of sources per bin. A few sources with extremely red, and hence possibly spurious, colours are not displayed.}
\label{fig:hrd}
\end{figure}

The colour--magnitude diagram of these sources in Fig.\,\ref{fig:hrd} shows that the exoplanet pipeline determined astrometric orbits for a large variety of stellar types.

\subsection{Validation}
\subsubsection{Distribution of inclination angles}\label{sec:cosi}
Under the reasonable assumption that the orientations of astrometric orbits are isotropic in space for an all-sky survey in the solar neighbourhood, the distribution of orbit inclination angles is a powerful metric with which to evaluate the ensemble of solutions. When observing with a perfect instrument, the cosine of the inclination is expected to be distributed uniformly. The one-dimensional nature of \gaia astrometry leads to a lower sensitivity to edge-on orbits ($\cos i \sim 0$), whereas the employed mathematical pipeline model leads to a suppression of face-on orbits ($\cos i \sim \pm1$) at a low signal-to-noise ratio \citep[for details see][]{2023A&A...674A..34G}. 

\begin{figure}[ht!]
\centering
\includegraphics[width=0.8\hsize]{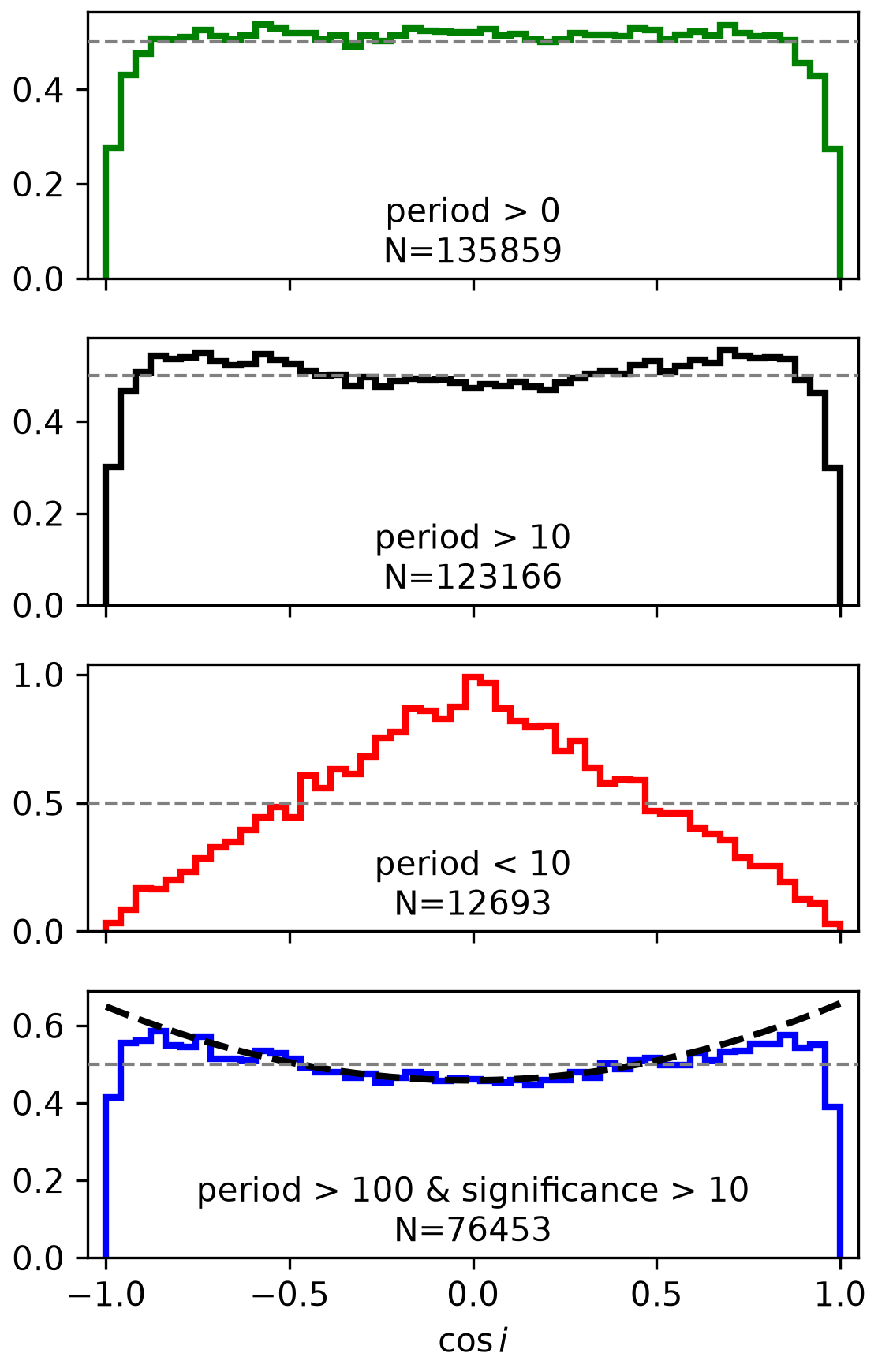}
\caption{Normalised distributions of $\cos i$ for \typeOrbAlt solutions and different selection cuts that are indicated at the bottom of each panel together with the number of selected solutions. Horizontal dashed grey lines indicate a uniform distribution. The dashed black line in the bottom panel indicates the empirical model for \gaia's sensitivity as derived in \citet{2023A&A...674A..34G}.}
\label{fig:cosi_validation}
\end{figure}

The right column of Fig.\ \ref{fig:filters} shows how the post-processing solution selection led to a reasonable inclination distribution. Figure \ref{fig:cosi_validation} shows the inclination distributions of published single-Keplerian solutions of type \typeOrbAlt. The bottom-left panel of Fig.\ \ref{fig:filters} shows that there is a bimodal period distribution, and a split at $P=10$\,day reveals that the short-period orbits are not distributed as expected. Therefore, we expect that the contamination with spurious orbits is much larger for that subsample compared to the longer period orbits. This is a consequence of applying period-agnostic quality criteria as defined in Sect. \ref{sec:filtering}.

The inclination distribution for $P>10$\,day orbits is as expected and the comparison of the empirical sensitivity model with a subset of $P>100$\,day orbits with a $\text{significance} of > 10$ shows an excellent match except for the face-on region affected by the `noise bias` as discussed in \citet{2023A&A...674A..34G}. Overall this validates the orbit solutions generated by the exoplanet pipeline.

The inclination distributions of multi-companion solutions are shown in Fig.\ \ref{fig:cosi_validation_mulitple}. It can be seen that the full samples of \typeOrbAltAccel and \typeOrbAltJerk are contaminated by spurious edge-on solutions, which can be mitigated by imposing a constraint on the semi-major-axis significance, for example. The inclination distributions of both orbits in the \typeOrbAltMult systems, however, exhibit less contamination and are close to uniform, which is a consequence of the more rigorous BIC penalty (Sect.\ \ref{sec:selection}). 

\subsubsection{Comparison with unresolved binary-pipeline solutions}
Approximately 84\,000 sources with an \typeoa solution also have an \typeOrb or \typeOrbPC solution in the same \nssTwoBodyOrbit table, where the latter two originate from the unresolved binary pipeline \citep{DR4-DPACP-216}. The same applies to $\sim$360 sources in \nssTwoBodyOrbitSupp. These two solutions from independent pipelines that apply different algorithms to the same input data offer the opportunity to cross-validate the results. We refer the reader to the applicable results reported in \citet{DR4-DPACP-216}.

\subsubsection{Comparison with spectroscopic binary pipeline solutions}
There are 12\,405 sources with both an \typeoa and a spectroscopic binary \citep[`SB1`,][]{DR4-DPACP-216} solution in the \nssTwoBodyOrbit table. Figure \ref{fig:OrbitalAlternative_period_period_SB1} compares the corresponding periods for the subset of 10\,531 \typeoa solutions with a significance of $>10$, which shows generally excellent agreement. The small population of sources for which the SB1 period is much shorter than the astrometric period could be due to triple systems. Although most of the systems with matching periods are likely binary stars, this comparison independently validates the orbital period determinations by the exoplanet pipeline.

\subsubsection{Multi-Keplerian solutions}
The periods of both orbits for the 1065 \typeOrbAltMult solutions are shown in Fig.\,\ref{fig:multi}. For 60 of these systems, the spectroscopic orbit pipeline determined a double-SB1 solution, designated with a solution type of `SB1SB1` in the \nssMultipleOrbits table. Figure \ref{fig:multi_sb1sb1} shows that the periods of both orbits agree remarkably well, which validates the multiple-Keplerian orbital fitting of the exoplanet pipeline. A more detailed discussion of the \typeOrbAltMult systems and their properties, for example the mutual orbit inclinations, is presented in \citet{DR4-DPACP-248}.

\subsubsection{Solutions with matching known exoplanets}
As a preliminary check we matched sources in the NASA Exoplanet Archive \citep{2025PSJ.....6..186C} queried on 19 September 2025 with the single-Keplerian solutions from the \gaia exoplanet pipeline. Requiring that the \gaia period $P_1$ agrees with the exoplanet archive period within the uncertainty $\sigma_{P_1}$ yielded 36 unique systems, which demonstrates that the \gaia pipeline indeed detects the astrometric orbits for a significant sample of known giant exoplanets. There are several possible reasons why a known system is not considered in this simple validation, for example if it obtained a solution in the \nssMultipleOrbits table or when it is located beyond the 200 pc horizon. 
As explained in Sect.\,\ref{sec:completeness}, a detailed evaluation of the completeness of the exoplanet pipeline is beyond the scope of this paper, but \citet{DR4-DPACP-292} includes a discussion of $\sim$100 known exoplanet systems in the context of \gdr{4}. More detailed analyses of the \gaia \ea for known exoplanets in combination with radial-velocity constraints and/or data from the literature are presented in \citet{DR4-DPACP-293} and \citet{DR4-DPACP-292}.

\subsection{Small mass-function systems}
\begin{figure}[ht!]
\centering
\includegraphics[width=\hsize]{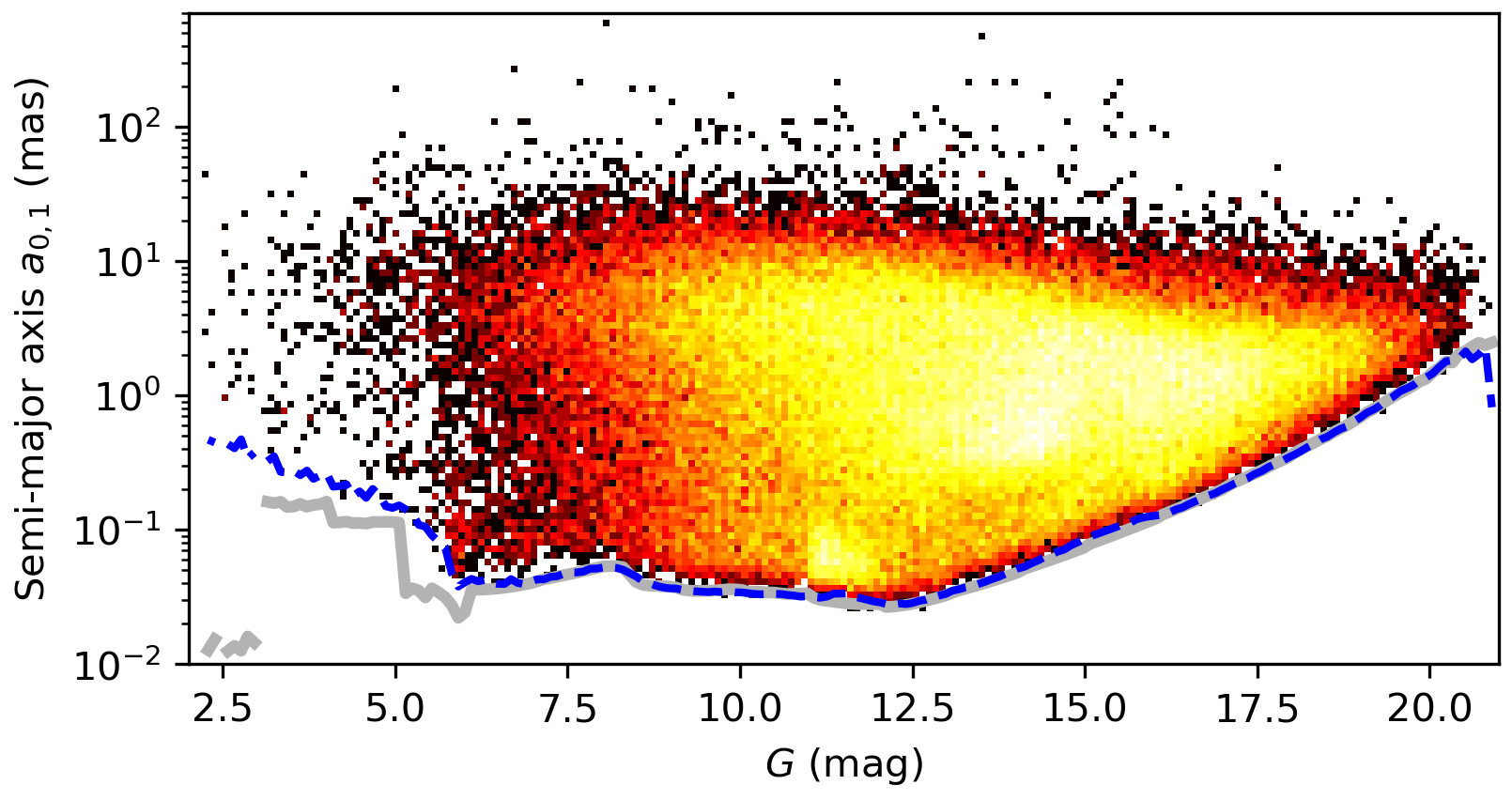}
  \caption{Density histogram of semi-major axis $a_{0,1}$ as a function of magnitude for the 135\,859 \typeoa solutions. The dashed blue curve shows the median robust scatter estimate \citep[RSE,][]{Lindegren:2012aa} of the fit residuals for the individual sources shown here, smoothed with a rolling window across magnitudes. The grey curve shows the median astrometric measurement uncertainty for individual sources, smoothed in the same way.}
     \label{fig:sma}
\end{figure}

Figure \ref{fig:sma} shows the semi-major axis of all \typeoa solutions as a function of magnitude. These solutions cover a magnitude range between $G\simeq2.2-20.8$ and a semi-major axis of $0.025 - 600$\, mas. The number of orbits with semi-major axes smaller than 0.1 mas is 8287. The lower envelope of the distribution is well reproduced by the median uncertainty of individual astrometric time series (grey curve). The sudden decrease in this metric for extremely bright sources with $G<3$ appears because for these sources the calibration model of the core astrometric solution \citep{DR4-DPACP-208} is no longer available, and the corresponding term in the uncertainty estimate of the \ea is set to zero. The dashed blue curve indicates the dispersion in the post-fit residuals and follows the precision curve closely over the nominal magnitude range of $G=6-20$. For brighter sources, for which \gaia was not initially designed \citep{GaiaCollaboration:2016aa}, unmodelled systematics lift the residuals above the corresponding precision curve.

Because of the generous mass-function cut at $f_{m,1} < 0.5 \, M_\sun$, most of these systems correspond to binary stars. Systems that may correspond to a star with an orbiting exoplanet have much smaller mass functions. In the following we treat systems with $f_{m,1} < 10^{-6} \, M_\sun$ as candidate exoplanet systems, neglecting any dependence on host-star mass. This threshold corresponds to dark companion masses of 16.7\,$M_\text{Jup}$, 10.5\,$M_\text{Jup}$, and 6.7\,$M_\text{Jup}$ around primary masses of 2\,$M_\sun$, 1\,$M_\sun$, and 0.5\,$M_\sun$, respectively. A more detailed physical characterisation of these candidates and the identification of twin-binary stars that also have very small mass functions goes beyond the scope of this paper, but a first discussion of these \gdr{4} systems can be found in \citep{DR4-DPACP-248,DR4-DPACP-292}. 

\begin{figure}[ht!]
\centering
\includegraphics[width=\hsize]{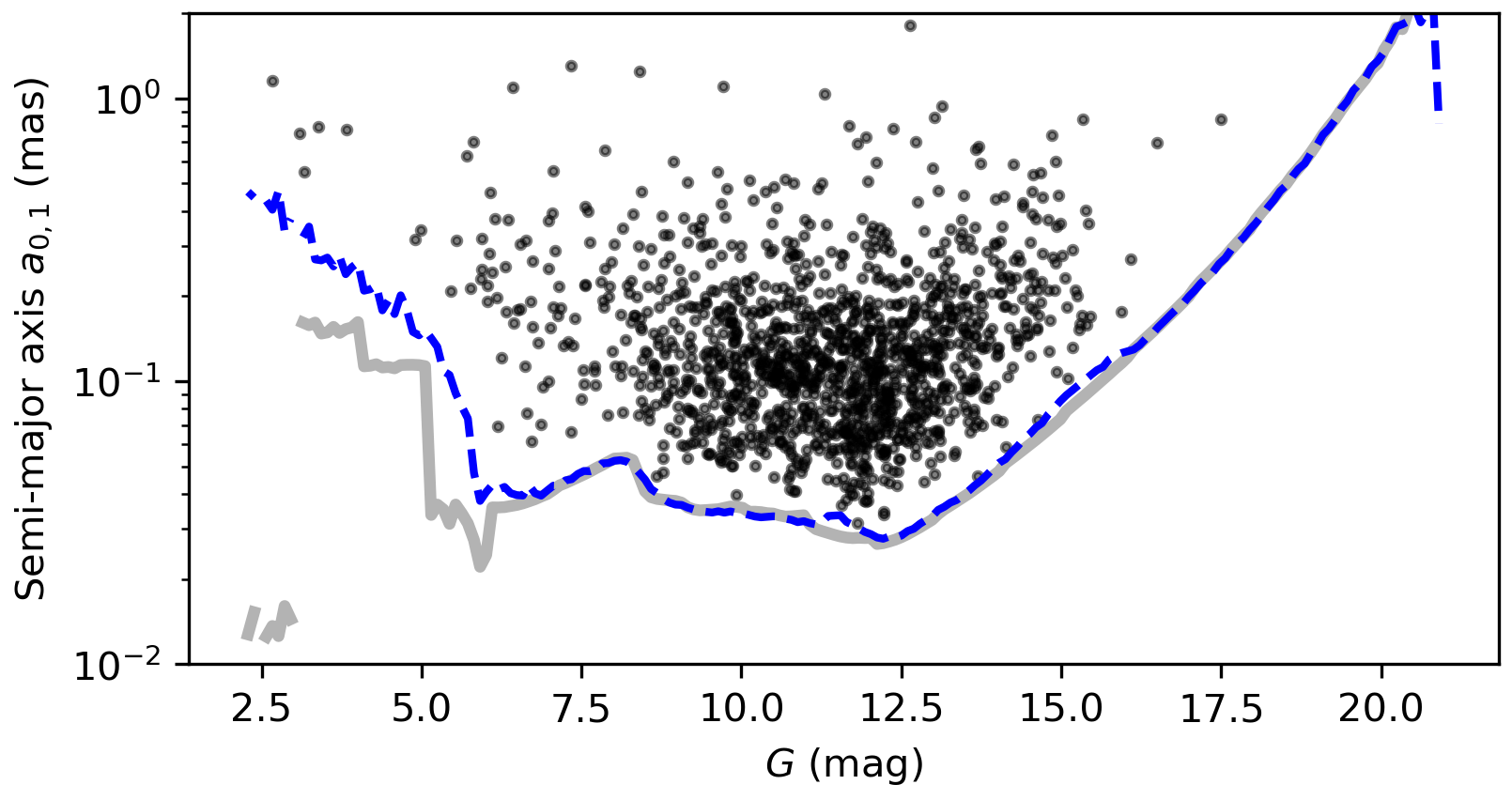}
  \caption{Semi-major axis $a_{0,1}$ as a function of magnitude for the 1293 \typeoa solutions with $f_{m,1} < 10^{-6} \, M_\sun$. The dashed blue and grey curves are the same as in Fig.\ \ref{fig:sma}.}
     \label{fig:sma2}
\end{figure}

Figure \ref{fig:sma2} shows the orbit sizes and magnitudes of 1293 \typeoa solutions with $f_{m,1} < 10^{-6} \, M_\sun$. As expected, these have predominantly small semi-major axes ($a_{0,1}<2$\ mas). Their inclination distribution in Fig.\,\ref{fig:cosi_validation_smallfm} has the expected shape. Figure \ref{fig:allskymap_small_massfunction} shows that the locations of these sources are uniformly distributed in the sky, as expected.

\subsection{Comparison with exoplanet detection thresholds}\label{sec:exot}
The potential of astrometric exoplanet discovery with \gaia around Sun-like stars has been established since the inception of the mission and documented in\ \citet{Perryman:2014aa} and \citet{2026AJ....171...18L}, for example. These works made assumptions on the exoplanet occurrence rates, the \gaia astrometric performance, and the detection thresholds for astrometric orbits to estimate the number of giant exoplanets that \gaia may discover. Here we evaluated those assumptions in light of the astrometric orbits determined by the exoplanet pipeline.

A necessary condition for exoplanet orbit discovery is the detection of small astrometric orbits. We therefore used the small mass-function systems defined in the previous section to investigate commonly used orbit detection metrics, while neglecting the contamination by twin binaries as astrophysical false positives.

\begin{figure}[ht!]
\centering
\includegraphics[width=\hsize]{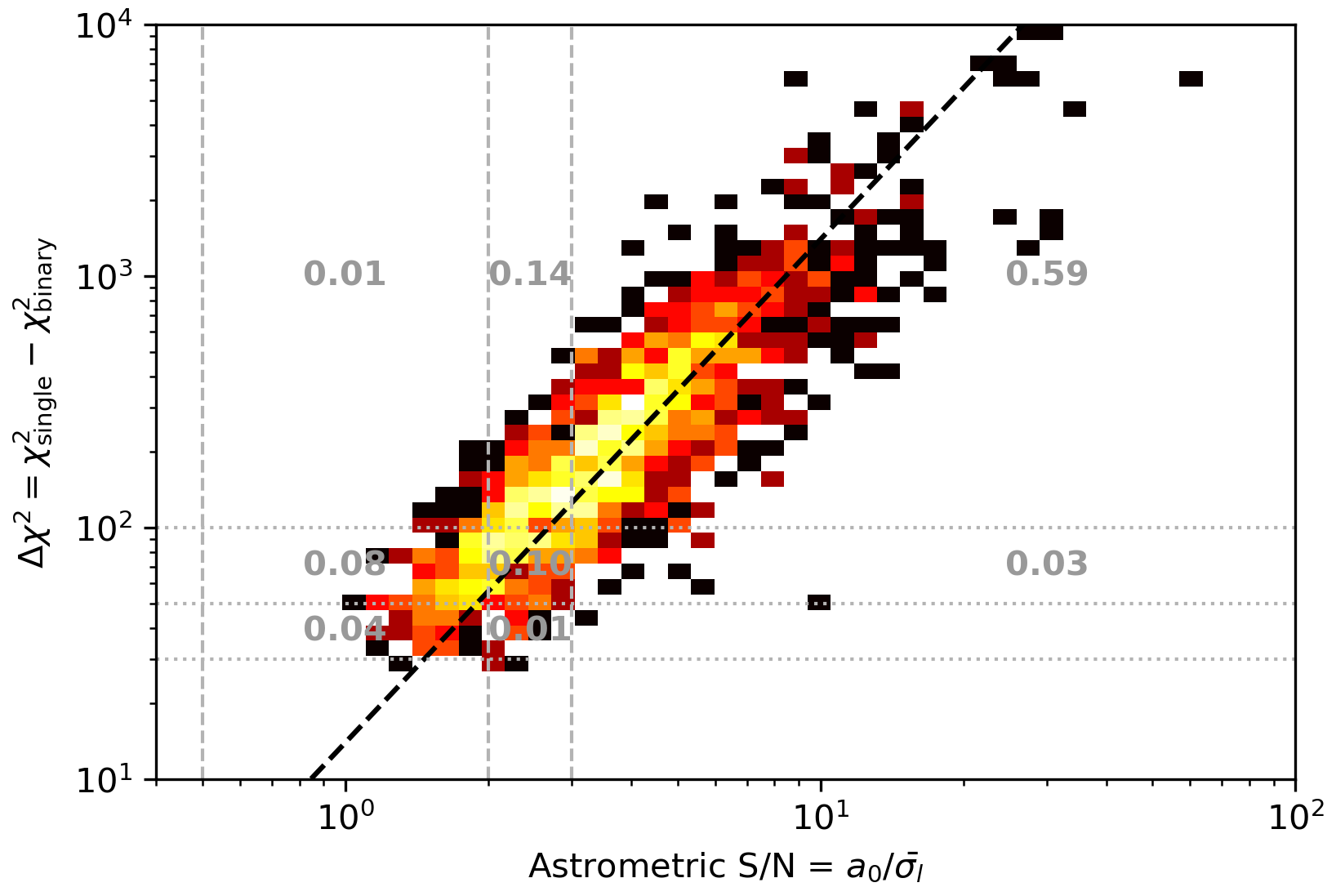}
  \caption{$\Delta \chi^2$ as a function of astrometric S/N for small mass-function systems $f_{m,1} < 10^{-6} \, M_\sun$ with \typeoa solutions. Horizontal dashed lines show threshold values of 30, 50, and 100, whereas vertical dashed lines show threshold values of 0.5, 2, and 3. Grey numbers indicate the fractions of systems contained in each of the delineated boxes. The dashed black line shows the theoretical relationship $\Delta \chi^2 = 14 (\text{S}/\text{N})^2$.}
     \label{fig:dchi2}
\end{figure}

\citet{Perryman:2014aa} evaluated detection metrics related to $\Delta \chi^2 = \chi^2_\text{single} - \chi^2_\text{binary}$ and the astrometric $\text{S}/\text{N} = a_{0}/\bar{\sigma_{l}}$, where $\bar{\sigma_{l}}$ is the uncertainty of an individual astrometric measurement. We computed these metrics for published \typeoa solutions using the $\chi^2$ without jitter term (Eq.\,\ref{eq:chi2}) and $\bar{\sigma_{l}}$ as the median uncertainty of a source's astrometric time series. The results in Fig.\,\ref{fig:dchi2} show that essentially all our solutions have $\text{S}/\text{N}>1$ and $\Delta \chi^2>30$. The relationship between both metrics as determined by \citet[][Fig.\,8]{Perryman:2014aa} is approximately valid, although on average our systems have slightly larger $\Delta \chi^2$ values. 

The simulations by \citet{Perryman:2014aa} defined $\Delta \chi^2$ thresholds of 30 (`marginal` detection), 50 (`reliable`), and 100 (`well-determined`), and about half of their predicted \gdr{4} exoplanet yield had $\Delta \chi^2 = 30-50$. This is in stark contrast with our small mass-function systems, only 5 \% of which fall into that bracket. Most of our solutions (74 \%) have $\Delta \chi^2 >100$.

\begin{figure}[ht!]
\centering
\includegraphics[width=\hsize]{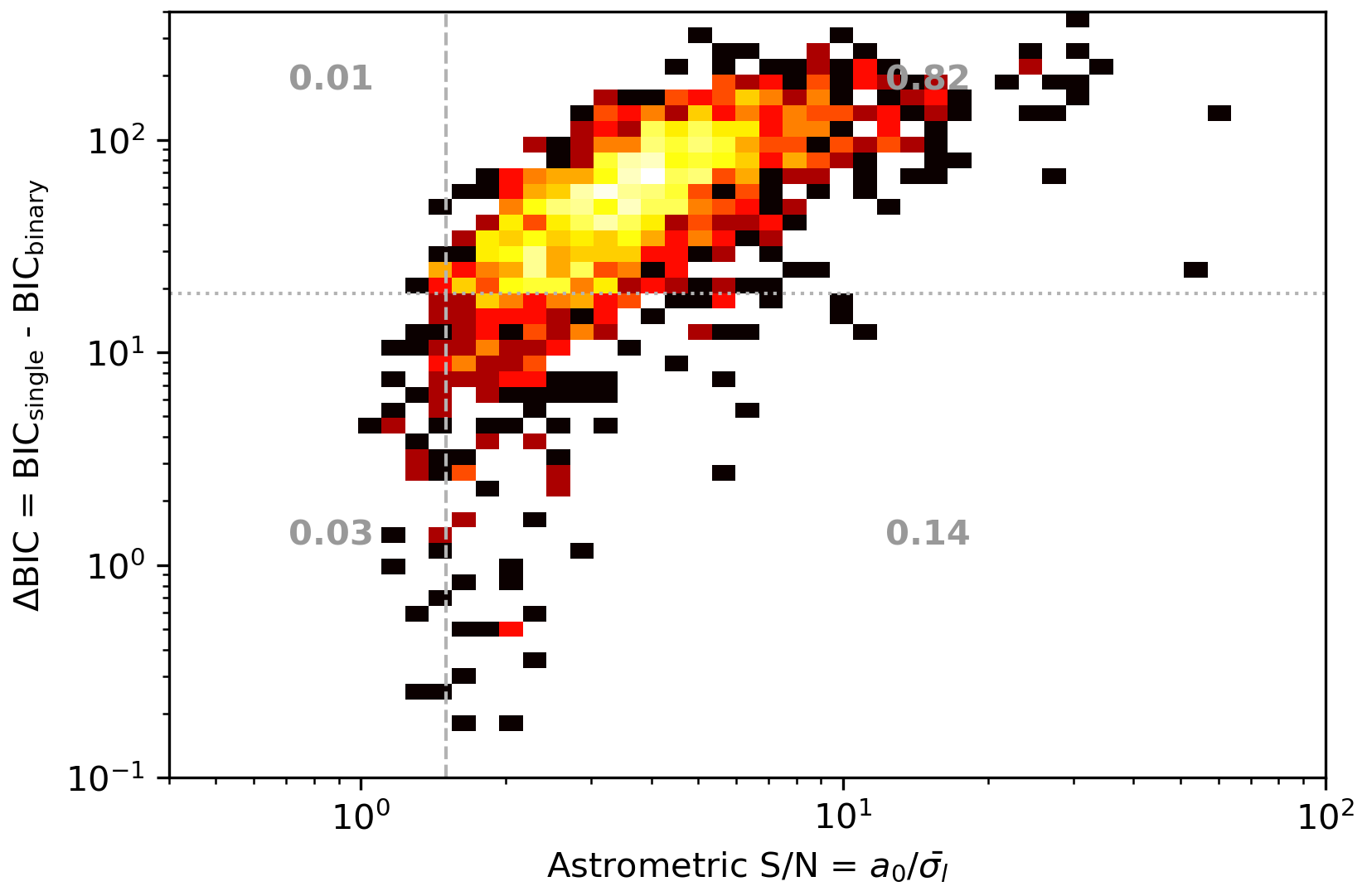}
  \caption{$\Delta\text{BIC}$ as a function of astrometric S/N for small-mass function systems $f_{m,1} < 10^{-6} \, M_\sun$ with \typeoa solutions.}
     \label{fig:dbic}
\end{figure}

\citet{2026AJ....171...18L} revised the expected \gdr{4} exoplanet yield and used a detection threshold of $\Delta \chi^2 > 50$, noting that the condition $\Delta \chi^2 > 30$ is too weak for most purposes. Their simulations indicate that $\Delta \chi^2 = 50$ corresponds to $\Delta\text{BIC}\simeq19$ and $\text{S}/\text{N}\simeq1.5$, which are the thresholds shown in Fig.\,\ref{fig:dbic}. Because we used a `loose` BIC penalty of $\Delta\text{BIC}>0$ when selecting the published solutions, a significant fraction ($\sim17\%$) have values below 19. Otherwise, the bulk of \typeoa solutions agrees with the  \citet{2026AJ....171...18L} thresholds of $\Delta \chi^2 > 50$ and $\Delta\text{BIC}>19$.

Overall, the majority ($\sim$74 \%) of our solutions have $\Delta \chi^2 >100$, a threshold that was not imposed explicitly but that is the result of a combination of empirical selection filters and that affects the completeness and purity of the published solutions. Because this effective $\Delta \chi^2$ threshold lies significantly above the exoplanet detection thresholds used for estimating the \gdr{4} exoplanet yield, it can be expected that the number of exoplanet detections in that same sample also lies below the simulation results. We discuss this aspect in Sect.\,\ref{sec:exoplanets}.

\subsection{Sources with spurious solutions in \gdr{3}}
After \gdr{3}, four false-positive orbit solutions concerning three exoplanet candidates and one binary-star candidate originating from the \gdr{3} exoplanet pipeline were identified and subsequently published as known issues\footnote{\url{https://www.cosmos.esa.int/web/gaia/dr3-known-issues\#FalsePositive}}. This was caused by a conversion error in the \gdr{3} processing software \citep{LL:JSA-018}. None of these four sources appear with significant orbital solutions in the \gdr{4} processing. The inspection of the corresponding \gdr{4} \ea shows no significant periodicity whatsoever, which confirms the false-positive classification of the \gdr{3} orbits. In particular, the data of HIP 66074 show no excess signal, implying that the astrometric signature of the exoplanet discovered in ground-based radial velocities by \citet{2023A&A...677L..15S} is not seen in the \gdr{4} epoch astrometry. The \gdr{3} of this star had been erroneously validated because RVs indicated variability with a period and phase that coincidentally agreed with the spurious \gdr{3} orbit. \citet{2023A&A...677L..15S} discussed the difficulties of reconciling the \gdr{3} orbit with high-precision RV follow-up, and the issue has now been settled with \gdr{4}, confirming the the analysis of \citep{LL:JSA-018}.

\section{Discussion}
We present the \gdr{4} astrometric exoplanet pipeline that uses epoch astrometry of nearby stars as input and determines maximum-likelihood solutions for a pre-defined set of astrometric models, followed by the selection of a `best` model for every source and the elimination of spurious solutions on the basis of empirical filters. The resulting small mass-function solutions enable a wide range of exoplanet science, including the study of giant-exoplanet mass distribution and multi-Keplerian systems \citep{DR4-DPACP-248} and the compilation of the \gdr{4} exoplanet candidate catalogue \citep{DR4-DPACP-292}. A few orbit representations are shown in Fig.\ \ref{fig:orbit_1d_summary_DR4_1457486023639239296_companion0}--\ref{fig:orbit_1d_summary_DR4_6110141563309613056_companion0}.

When implementing this pipeline, the \gaia DPAC made choices motivated by practical constraints but also to cover a parameter space that was as wide as possible in terms of stellar magnitude and colour or orbital period, for example, with as little fine-tuning as possible. One cardinal change of \gdr{4} is that the \ea data are now publicly available which means that anyone can approach the same task independently. 

This paper offers guidance to the scientific community for developing alternative pipelines. The availability of \ea means that every conceptual step of the DPAC pipeline can be reproduced and optimised. As examples, we note that there are significant opportunities for tailored approaches addressing the extremes of parameter space, for example very bright, red, or faint stars. These can benefit from fine-tuned input/output filtering and algorithms. The differences in the results between the original and supplementary pipeline runs, which were necessary to recover the very bright star solutions, demonstrate that subtle changes in the input data selection can have significant effects. 
The treatment and filtering of spurious solutions due to \gaia scan-angle effects\footnote{See e.g.\ the related table \gdrt{4}.\texttt{spurious\_signal} \url{https://gea.esac.esa.int/archive/documentation/GDR4/Gaia_archive/chap_datamodel/sec_dm_main_source_catalogue/ssec_dm_spurious_signal.html}.} presented here can also be improved upon, which will result in a larger number of robust astrometric orbit detections. 

\subsection{Selection function, completeness, and exoplanet population studies}\label{sec:completeness}

In Sect.\ref{sec:filtering} we showed how empirically defined filtering criteria removed conspicuous populations of spurious orbital solutions. Inevitably, these filters also eliminated genuine orbital signals to an extent that has not been fully characterised. Our goal was to define an initial set of filters that are effective over a broad range of parameter space in terms of source magnitude, parallax, orbital period, and orbit significance, for example. As demonstrated in Fig.\,\ref{fig:cosi_validation}, the resulting selection function yielded reasonable solution samples with $P>10$\,d but resulted in significant contamination with spurious solutions with $P<10$\,d.

These limitations of the orbit catalogues originating from the \gdr{4} exoplanet pipeline must be considered by users that seek using them for population studies. With the publication of the underlying \ea in \gdr{4}, users will, however, be able to design their own analysis pipelines, possibly dedicated to specific science cases, and characterise their respective selection functions \citep[cf.][]{2023A&A...669A..55C,2024OJAp....7E.100E} that are influenced by input data curation, model selection, and solution filtering. The scan-angle-related signals introduced by partially resolved binary stars will have to be accounted for by estimating which kinds of binary configurations cause spurious orbit detections.

Users wishing to study the occurrence rates of exoplanets, brown-dwarf companions, and binary stars using \gdr{4} astrometric data should incorporate detection limits, for example from comprehensive injection-and-recovery studies, determined for individual systems with their ensemble-level selection function to estimate the detection completeness. Given the richness and diversity of \gdr{4}, it can be expected that not a single approach can address all science cases equally well and methods tailored to the detection the smallest signals may be necessary to determine robust \gaia exoplanet occurrence rates.

\subsection{Parameter space not covered by this pipeline}
Independently of pipeline implementation aspects, the scientific community will be able to search for exoplanets in a parameter space not covered by this pipeline. Most notably, expanding the search horizon beyond our volume limit of 200 pc will explore a new discovery space for giant exoplanets and a very large reservoir of brown-dwarf companions that can be detected out to larger distances \citep{2022A&A...661A.151H}. We note that the unresolved binary pipeline \citep{DR4-DPACP-216} determined astrometric orbits beyond 200 pc, but using a different and simpler algorithm.    

Two main constraints for DPAC pipeline processing were the computing time allocated for the task and the rigidity of code that has to be implemented within strict configuration control. While the former resulted in the limitation in the number of sources to be processed, i.e.\ effectively in the 200 pc horizon, the latter limited the agility of algorithm improvements. Neither of these constraints applies to the community. As an example, \citet{LL:JSA-022} demonstrated how to compute the astrometric periodograms for 1.8 billion \gaia astrometric time series in less than 2 weeks using Python and four standard computing nodes\footnote{The data resulting from this project were neither published nor used in \gdr{4} data processing.}.

Among the many other possible improvements, we highlight the inclusion of \ea data acquired before 29 November 2014, which was erroneously discarded during the pipeline processing, the search for signals with periods of $<1$\,day, which may not be relevant for astrometric exoplanet discovery but for other science cases, and the recovery of solutions that were discarded unnecessarily by the exoplanet pipeline; see Sect.\  \ref{sec:dnu}.

\subsection{The number of astrometric exoplanets detectable in \gdr{4}}\label{sec:exoplanets}
Expectations concerning the number of giant exoplanets to be discovered in \gdr{4} are very high. Using a detection threshold of $\Delta \chi^2 >50$, \citet{2026AJ....171...18L} predicted the discovery of $7500 \pm 2100$ giant exoplanets with masses $<13\,M_\text{Jup}$ around main-sequence stars in \gdr{4} astrometry data, where the main source of uncertainty is the uncertain giant-exoplanet occurrence rate.

To put this number into perspective, we need to distinguish several related ensembles: (a) the number of astrometric exoplanet candidates identified by the \gaia consortium and published with \gdr{4}; (b) the number of astrometric exoplanet candidates that can be identified in the \gdr{4} astrometry by the scientific community; and (c) the number of \gdr{4} astrometric exoplanets that will be confirmed by community analyses and a follow-up of ensembles (a) and (b).

Ensemble (a) is presented in \citet{DR4-DPACP-292} and uses the orbital solutions determined in this paper, in \citet{DR4-DPACP-216}, and the results from \citet{DR4-DPACP-248} as inputs. It contains a fraction of false positives in terms of orbit detection and astrophysical interpretation, as discussed in \citet{DR4-DPACP-248}, whose authors demonstrate the effective elimination of spurious orbits and twin-binaries to determine a first robust exoplanet sample. Ensemble (a) is smaller than (b) because of the limitations and choices made in its definition. The ensemble (b) will be compiled by the community in the years following \gdr{4} and its size will depend on the usual trade-off between completeness and purity. The elimination of contamination from spurious orbits and astrophysical false positives will improve significantly as time passes and eventually allow high levels of purity to be reached. Ensemble (c) will likely take a decade to be completed, because many of the low-S/N and long-period candidates identified in \gdr{4} may be refined with \gdr{5} and the optimisation of signal extraction and confirmation will require time and resources.

The numbers predicted by \citet{2026AJ....171...18L} and other similar works should be compared to ensemble (c), not to (a) or (b). Nevertheless, our analysis in Sect.\,\ref{sec:exot} already indicates that the contribution of the exoplanet pipeline to ensemble (a) is much smaller than 7500, mainly because its effective detection threshold is much closer to $\Delta \chi^2 >100$, but also because $\sim$20 \% of the \citet{2026AJ....171...18L} mock planets are beyond the exoplanet pipeline's 200 pc distance limit. The other contributor to ensemble (a) is the unresolved binary pipeline \citep{DR4-DPACP-216}, which has a different effective detection threshold and a different distance limit\footnote{Within 200 pc, the published solutions of both pipelines can be compared by selecting sources with, for example,\ both an \typeOrb and \typeOrbAlt solution.}. 

Another effect that reduces the size of ensemble (a) is the filtering that is necessary to eliminate the spurious solutions related to scan-angle-related effects; see\ Fig.\,\ref{fig:filters}. Those filters also eliminate valid solutions and hence reduce the number of exoplanet detections. This effect was not considered in the simulations of \ \citet{2026AJ....171...18L}, for example.

\subsection{Astrometric orbits of very bright stars}
Although the \gaia mission was not designed to observe stars brighter than $G\lesssim5.7$\,mag \citep{GaiaCollaboration:2016aa}, the recognition of the scientific relevance of these stars --- especially for exoplanets \citep{JSA-001} --- paired with the technical opportunity to effectively eliminate the bright limit of \gaia \citep{Martin-Fleitas:2014wu}, led to the implementation of several approaches towards a complete \gaia census of very bright stars \citep{Sahlmann:2016ac,DR4-DPACP-268}.

As a result, the astrometric exoplanet pipeline produced published solutions for $\sim700$ sources with $G<5.7$\,mag, $\sim$9 of which have small mass functions compatible with extrasolar planets. As an outstanding example, we highlight $\beta$ Pic, a $G\simeq3.8$ star that hosts one of the first directly imaged exoplanets $\beta$ Pic\,b \citep{Lagrange:2010qf}. The \gdr{4} \typeoa orbit of this star, shown in Fig.\,\ref{fig:orbit_1d_summary_DR4_4792774797545800832_companion0}, 
corresponds to the second giant planet in this system, $\beta$ Pic\,c \citep{2020A&A...642L...2N}. The \gdr{4} period $P_{1} = 1313\pm54$\,d
and semi-major axis $a_\text{0,1} = 0.77 \pm 0.14$\,mas of this almost edge-on orbit are in general agreement with the literature values 
of $P_\text{lit,c} = 1202^{+26}_{-11}$\,d and $a_\text{0,lit,c} = 0.63\pm0.06$\,mas \citep{2026ApJ..1006L..10S}. The successful \gaia detection of exoplanet orbits around very bright stars is a further validation of the efforts made to enable \gaia very bright star observations.

\section{Conclusions}
We present the design and implementation of the \gdr{4} astrometric exoplanet pipeline. It produced 150\,830 Keplerian-orbit solutions that are published across four tables in the \gdr{4} archive. This pipeline is the only one that modelled unresolved astrometric systems with more than one companion, i.e.\ triple systems, which correspond to solutions that include astrometric accelerations and two-Keplerian models, where the latter are relevant for circumbinary exoplanets \citep{Sahlmann:2015aa,2026MNRAS.547ag450B}.

The pipeline successfully discovers the astrometric orbits of stars with binary, brown-dwarf, and giant exoplanet companions, including many known systems \citep{DR4-DPACP-292,DR4-DPACP-293} and new discoveries \citep{DR4-DPACP-248}. Beyond those initial explorations, these orbital solutions represent a first basis for the discovery of giant exoplanets with \gdr{4}. With this data release, \gaia begins to fulfil the long-awaited promise of astrometry for cool-giant exoplanets. 

Because this is the first large-scale application of a new observational technique in the field of exoplanet science, we must expect the unexpected, and we are looking forward to the surprising discoveries that \gaia astrometry will enable.

\begin{acknowledgements}
This work presents results from the European Space Agency (ESA) space mission {\it Gaia}. {\it Gaia} data are being processed by the {\it Gaia} Data Processing and Analysis Consortium (DPAC). Funding for the DPAC is provided by national institutions, in particular the institutions participating in the {\it Gaia} Multilateral Agreement (MLA). The {\it Gaia} mission website is \url{https://www.cosmos.esa.int/gaia}. The {\it Gaia} archive website is \url{https://archives.esac.esa.int/gaia}. The detailed list of acknowledgements for the {\it Gaia} mission and data processing can be found in \citet{DR4-DPACP-297} and at \url{https://gea.esac.esa.int/archive/documentation/GDR4/Miscellaneous/sec_acknowl/}. 
Instructions for how to acknowledge the use of {\it Gaia} data are given at \url{https://www.cosmos.esa.int/web/gaia-users/credits}.

This research has made use of the NASA Exoplanet Archive, which is operated by the California Institute of Technology, under contract with the National Aeronautics and Space Administration under the Exoplanet Exploration Program.

This research has made use of the SIMBAD database, operated at CDS, Strasbourg, France \citep{Wenger:2000ve}, of \texttt{astropy}, a community-developed core Python package for Astronomy \citep{Astropy-Collaboration:2013aa}, \texttt{scipy} \citep{Jones:2001aa}, \texttt{numpy} \citep{Oliphant2007}, \texttt{ipython} \citep{Perez2007}, \texttt{pandas} \citep{jeff_reback_2022_6408044}, \texttt{matplotlib} \citep{hunter2007}, and \texttt{astroquery} \citep{2019AJ....157...98G}, and of \texttt{pystrometry}, an open source Python package for astrometry time-series analysis \citep{johannes_sahlmann_2019_3515526}. We thank the referee for the helpful comments, which have helped us improve the clarity of the manuscript.

\end{acknowledgements}

\bibliographystyle{aa} 
\bibliography{refs} 
\begin{appendix}

\section{Tables and figures}

\begin{figure*}[h!]
\centering
\includegraphics[width=\hsize]{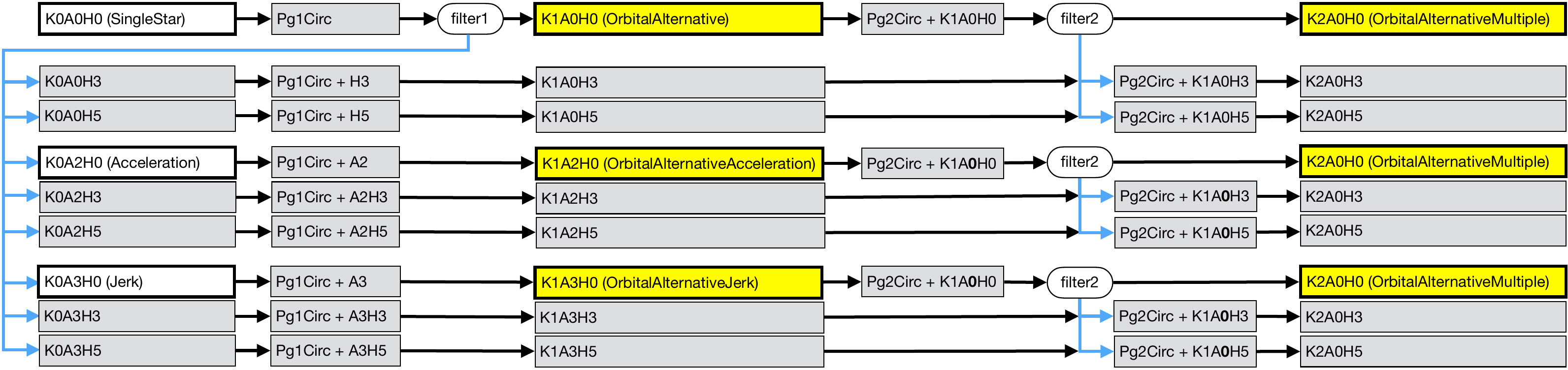}
    \caption{Illustration of solution selection, where black arrows indicate a model-parameter dependency and blue arrows indicate a model-execution dependency. Every rectangle corresponds to a model evaluation and "Pg1Circ" corresponds to the periodogram computation to identify the first orbital component.
    "Pg2Circ" corresponds to the periodogram to identify a potential second orbital component, in which the non-linear parameters of the first orbital component (K1) are fixed and any acceleration terms are always ignored (hence always A0).
    Round-edged boxes indicate the applied filters. "filter1" corresponds to $\text{FAP}_\text{Pg1}<0.5$ and "filter2" corresponds to $\text{FAP}_\text{Pg2}<0.01 \, \& \,(P_\text{Pg1}-P_\text{Pg2})/\max(P_\text{Pg1},P_\text{Pg2}) >= 0.2$  If a filter is not passed, all arrows extending from it are interrupted. Grey-filled boxes correspond to non-competing internal models that cannot be exported. Though all thick-edged models can compete in the model comparison, only the best \texttt{OrbitalAlternative[*]} models indicated  with yellow boxes, are eligible to be exported, see Table~\ref{table:exported_models}. The periodogram best-period comparison in \textit{filter2} is intended to avoid two-Keplerian models with components that would be too close in period and thus likely be spurious. 
    }
     \label{fig:selection}
\end{figure*}

\begin{figure}[ht!]
\centering
\includegraphics[width=\hsize]{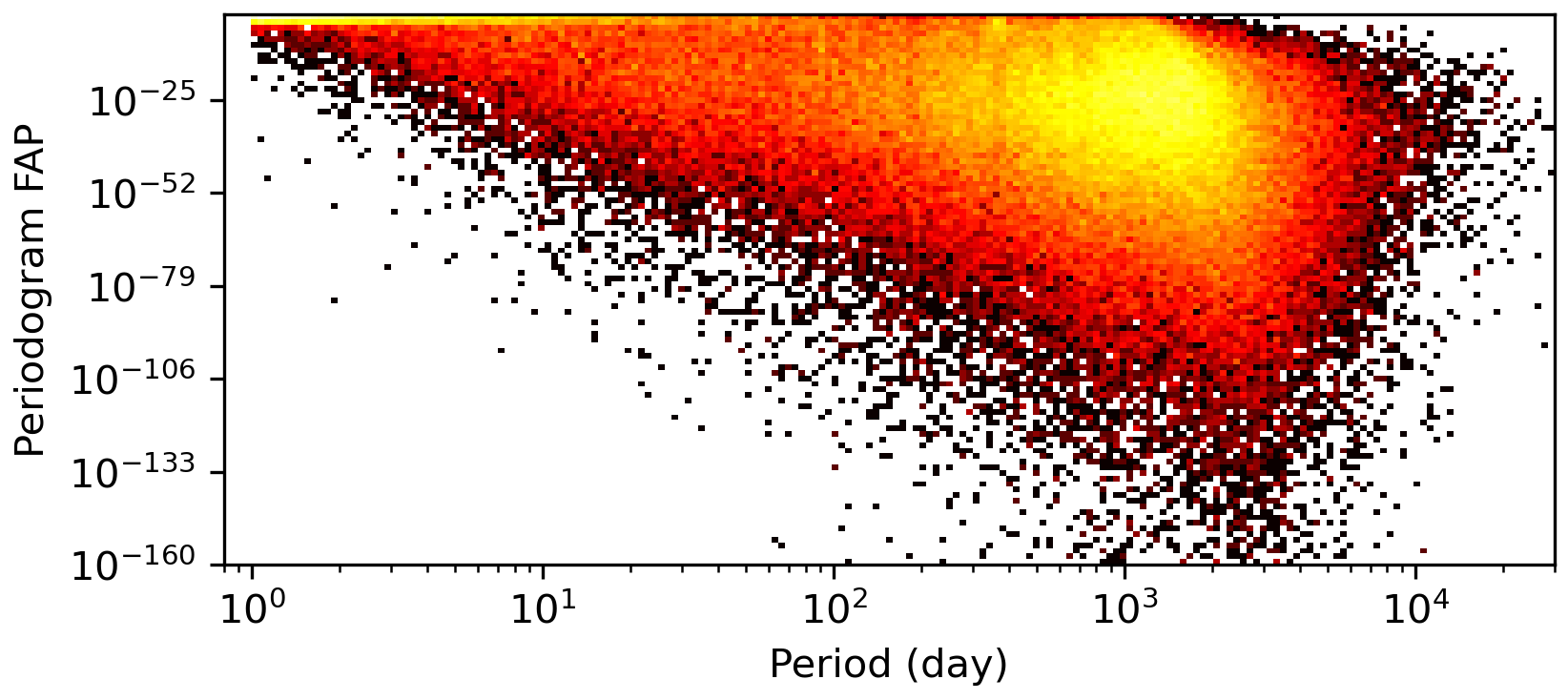}
  \caption{Density histogram of periodogram FAP as a function of orbital period for the 132616 published single-Keplerian solutions. A few solutions have FAP values below the display limit.}
     \label{fig:fap}
\end{figure}

\begin{figure}[ht!]
\centering
\includegraphics[width=0.8\hsize]{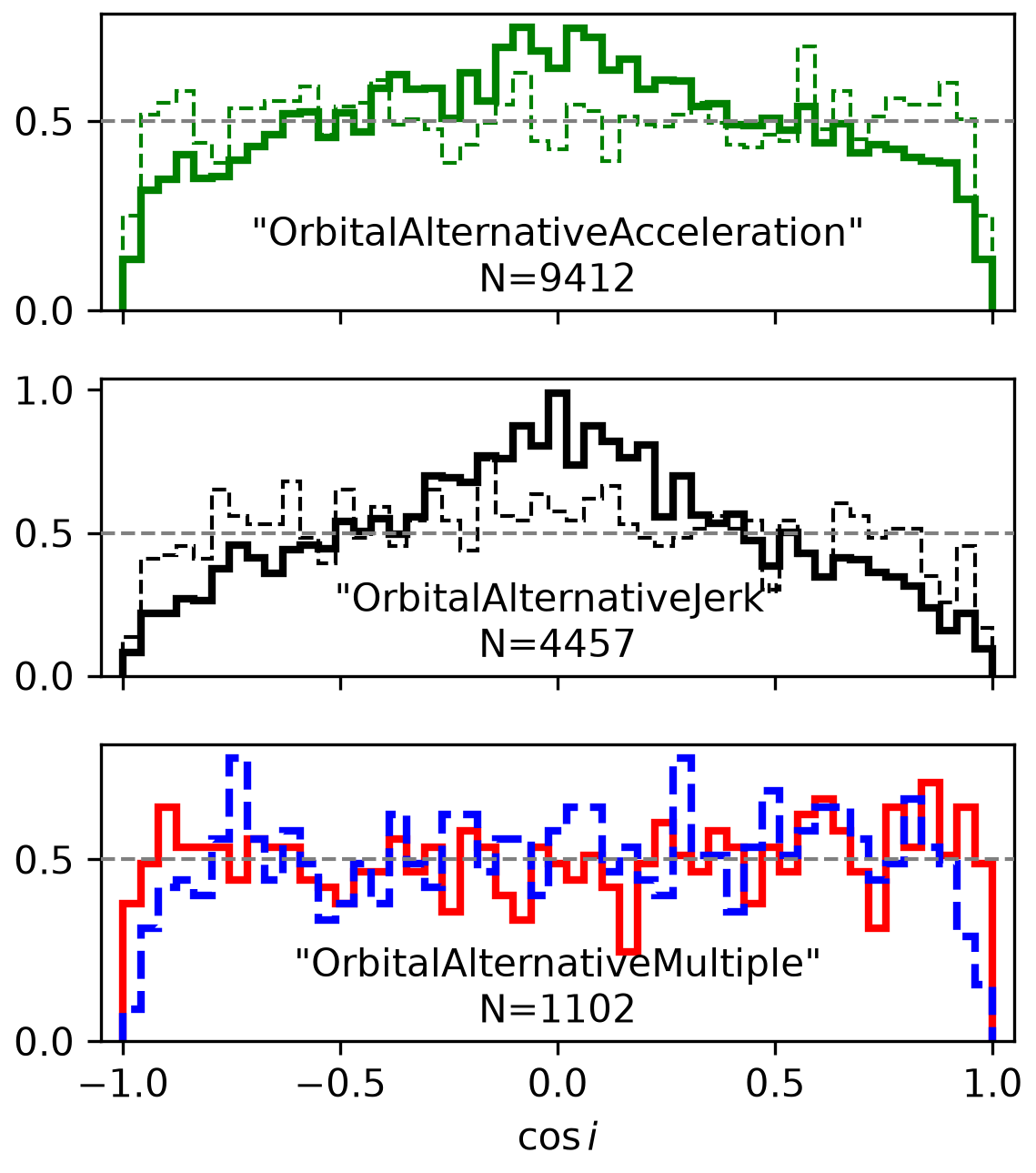}
\caption{Normalised distributions of $\cos i$ for \typeOrbAltAccel (top), \typeOrbAltJerk (middle), and \typeOrbAltMult (bottom) solutions. In the top two panels, the dashed line indicates a further selection of $\text{significance} > 10$ solutions. Horizontal grey dashed lines indicate a uniform distribution. The dashed line in the bottom panel shows the distribution of the `inclination2` field that corresponds to the second Keplerian.}
\label{fig:cosi_validation_mulitple}
\end{figure}

\begin{figure}[ht!]
\centering
\includegraphics[width=\hsize]{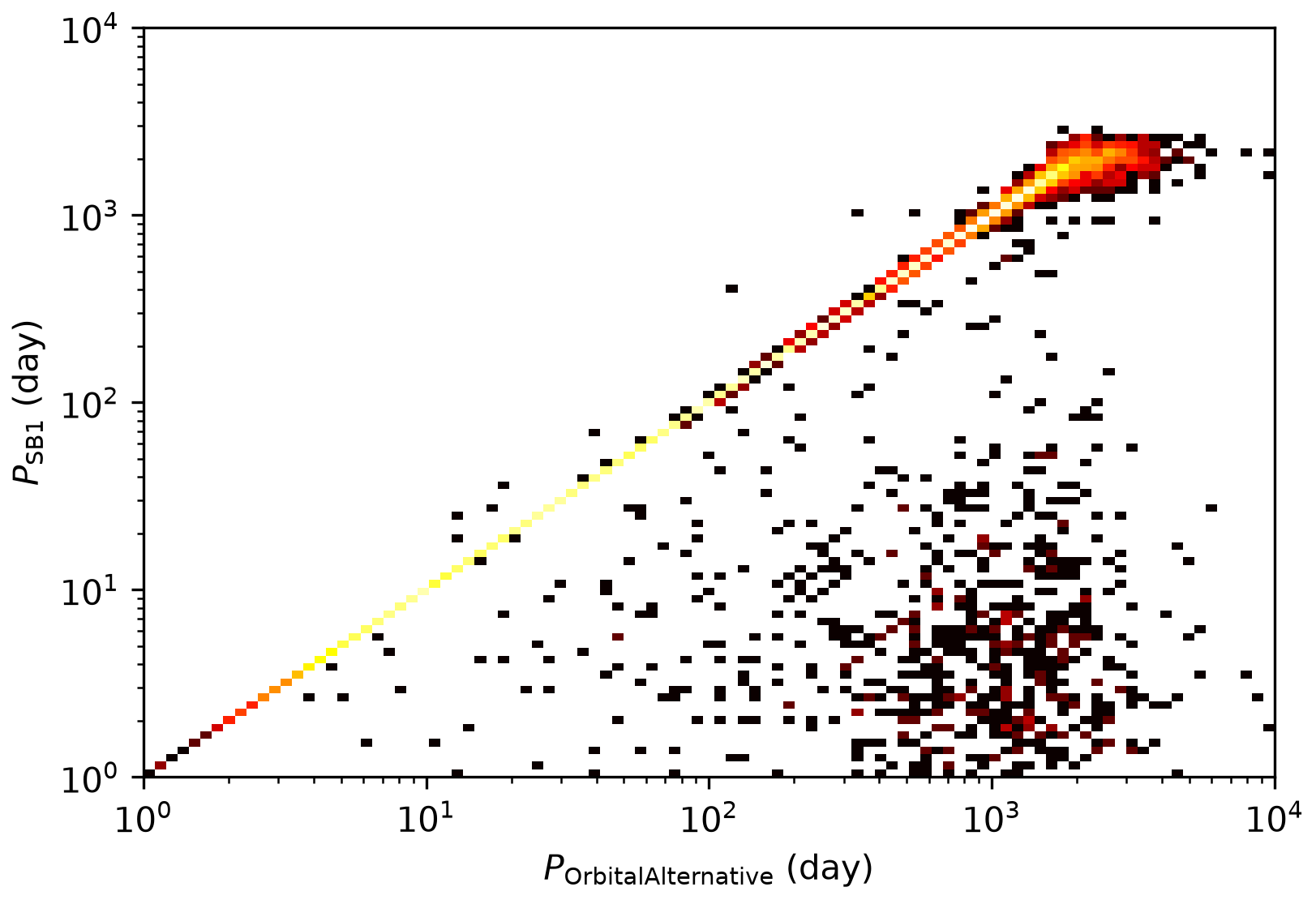}
\caption{Density histogram of `SB1` spectroscopic period as a function of the astrometric period for \typeoa sources that have both independent solutions published in \nssTwoBodyOrbit.}
\label{fig:OrbitalAlternative_period_period_SB1}
\end{figure}
\begin{figure}[ht!]
\centering
\includegraphics[width=\hsize]{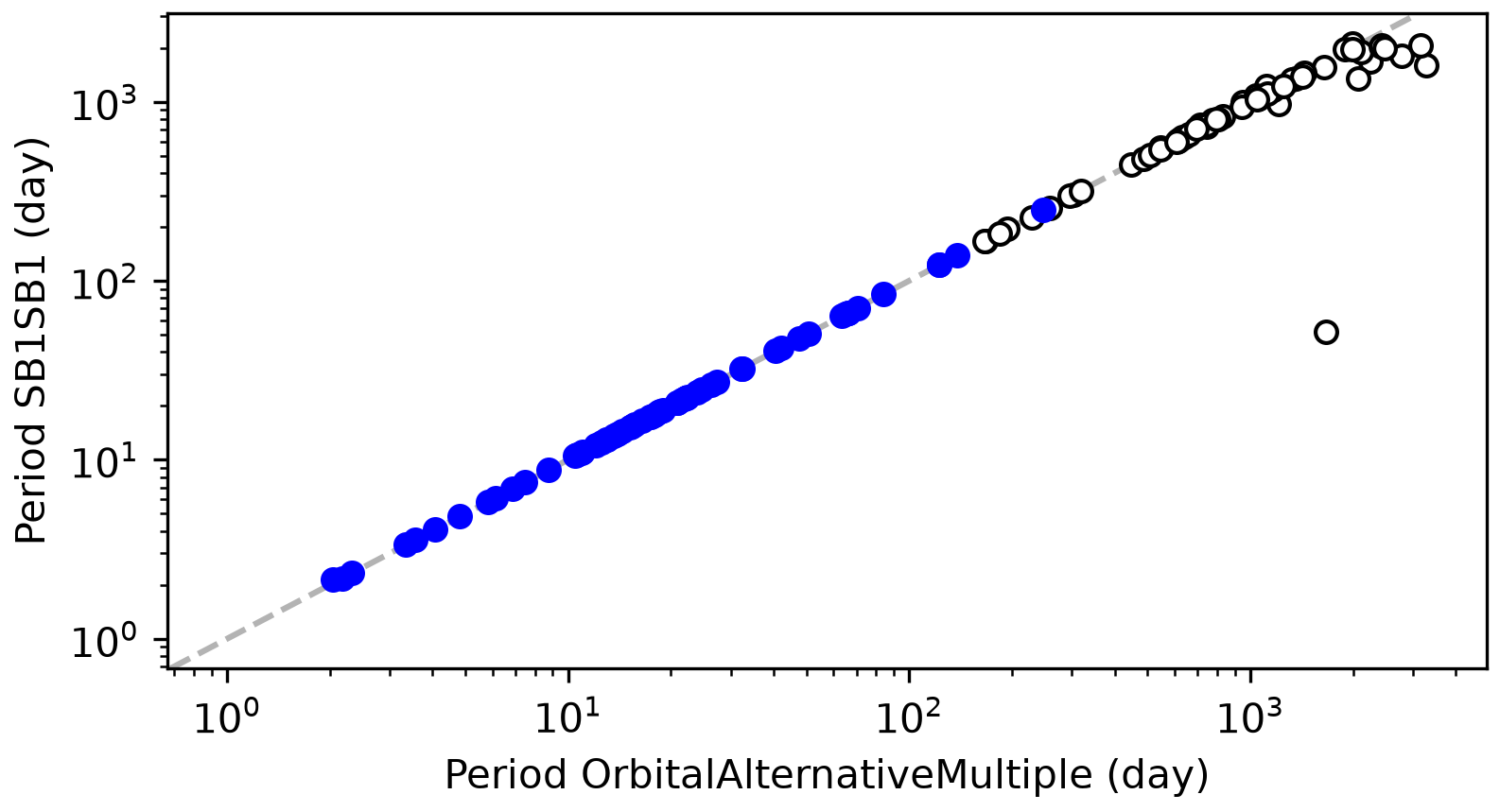}
\caption{Spectroscopic periods as a function of astrometric periods for 60 systems with double-Keplerian solutions in both astrometry and spectroscopy. The blue solid symbols indicate the shorter period and the open black symbols indicate the longer period.}
\label{fig:multi_sb1sb1}
\end{figure}

\begin{figure}[ht!]
\centering
\includegraphics[width=\hsize]{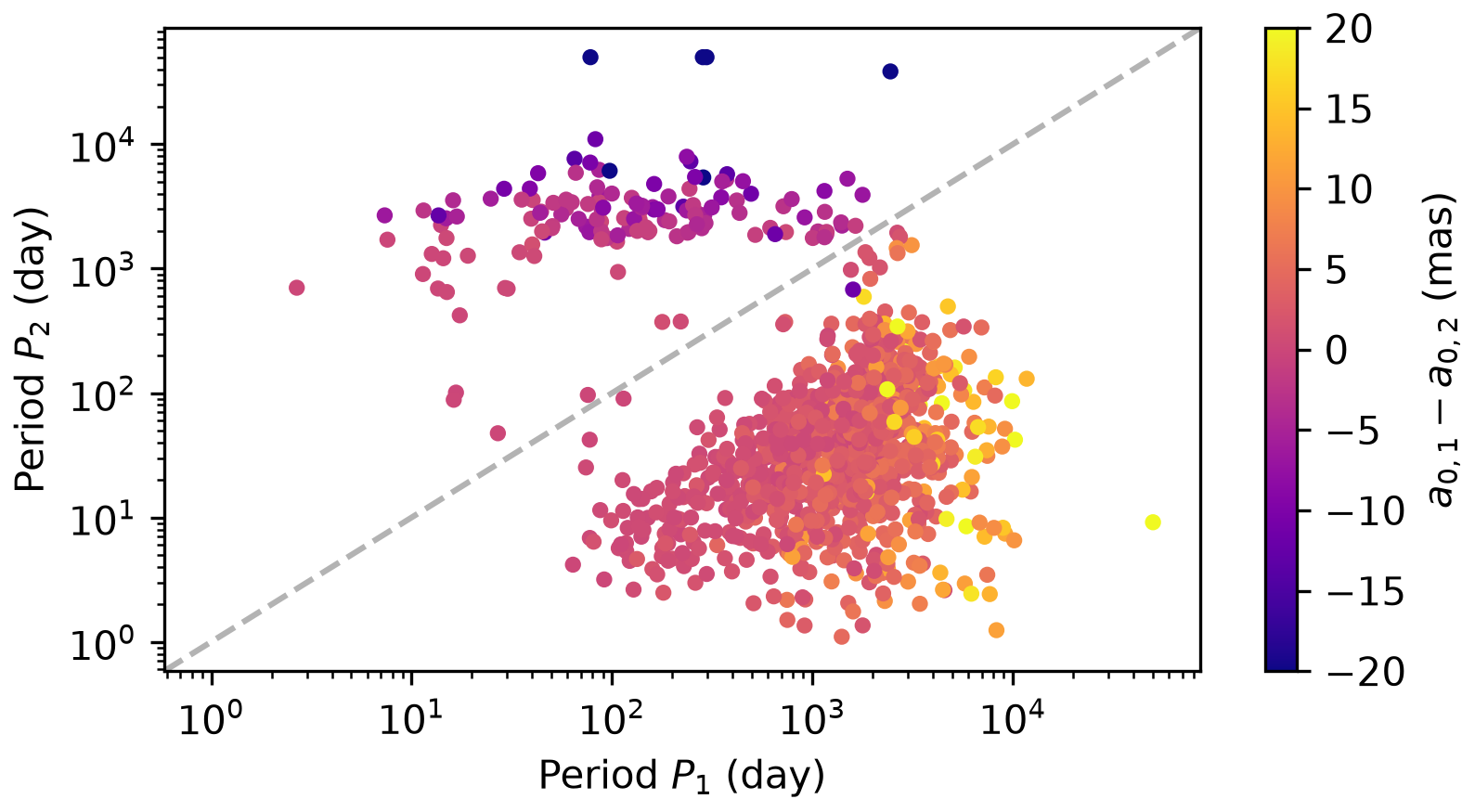}
\caption{Period $P_2$ for the second Keplerian as a function of the period $P_1$ of the first Keplerian for 1065 \typeOrbAltMult solutions. The symbols are coloured by the difference in orbit semi-major axes size.}
\label{fig:multi}
\end{figure}

\begin{figure}[ht!]
\centering
\includegraphics[width=0.8\hsize]{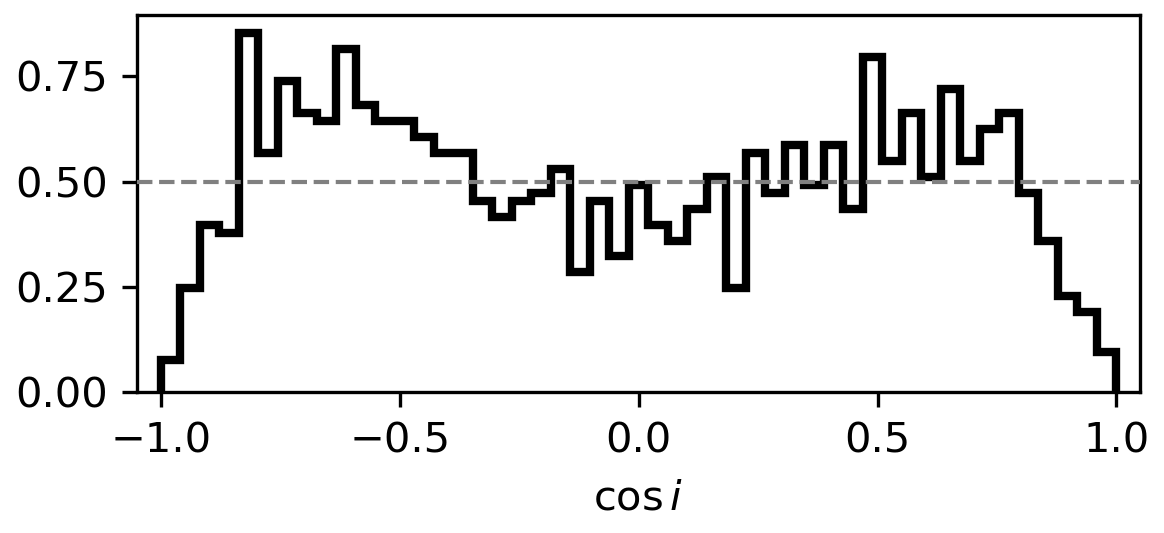}
\caption{Normalised distributions of $\cos i$ for \typeoa solutions with $f_{m,1} < 10^{-6} \, M_\sun$.}
\label{fig:cosi_validation_smallfm}
\end{figure}

\begin{figure}[h!]
\centering
\includegraphics[width=\hsize]{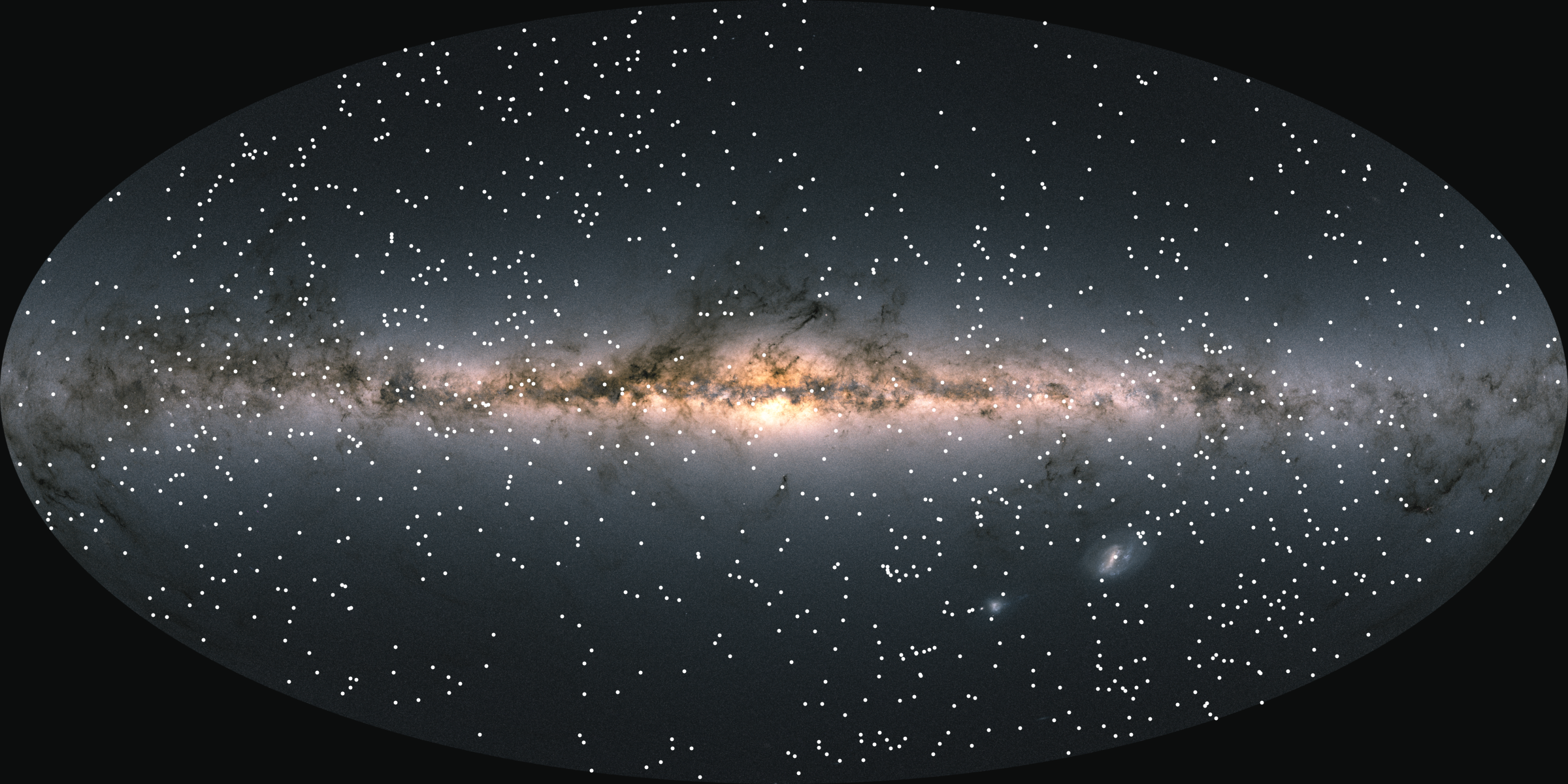}
  \caption{On-sky location of the sources with mass function $f_{m,1} < 10^{-6} \, M_\sun$. The background is the \gdr{3} all-sky map. {The map is available from \url{https://www.esa.int/ESA_Multimedia/Images/2020/12/The_colour_of_the_sky_from_Gaia_s_Early_Data_Release_3}. Figure created with \url{https://github.com/henrysky/milkyway_plot} and \url{https://github.com/valentinreichel/milkyway_plot/tree/Valentin_add-gaia-faceon-map}.}}
     \label{fig:allskymap_small_massfunction}
\end{figure}

\begin{table*}[ht!]
\caption{List of exported models. The solution\_type is the same as in \nssTwoBodyOrbit and $N_\text{param}$ is the number of free model parameters.}            
\label{table:exported_models}    
\centering                        
\begin{tabular}{l c c c c c c c}      
\hline\hline               
solution\_type & $w_\mathrm{ss}$ & $w_\mathrm{A2}$ & $w_\mathrm{A3}$ & $w_\mathrm{K,1}$ & $w_\mathrm{K,2}$  & $w_\mathrm{H,m}$ & $N_\text{param}$\\    
\hline                     
   OrbitalAlternative & x &  &  & x &  & & 13 \\    
   OrbitalAlternativeAcceleration & x & x &  & x &  &  & 15 \\    
   OrbitalAlternativeJerk & x & x & x & x &  & & 17 \\    
   OrbitalAlternativeMultiple & x &  &  & x & x & & 20 \\    
\hline                                 
\end{tabular}
\end{table*}

\begin{table}
\caption{\label{tab:archiveTabFieldsDR4} List of non-empty fields in the \gdrt{4}.\nssTwoBodyOrbit and \gdrt{4}.\nssTwoBodyOrbitSupp tables with \nssSolutionType = \typeOrbAlt. Parameter names link directly to the 
\href{https://gea.esac.esa.int/archive/documentation/GDR4/Gaia_archive/chap_datamodel/sec_dm_non--single_stars/ssec_dm_nss_two_body_orbit.html}{online data model documentation}.
}

\centering
\begin{tiny}
\begin{tabular}{llll}
\hline\hline
\gdr{4} table field name & unit & symbol & notes \\
\hline
\href{https://gea.esac.esa.int/archive/documentation/GDR4/Gaia_archive/chap_datamodel/sec_dm_non--single_stars/ssec_dm_nss_two_body_orbit.html#nss_two_body_orbit-solution_id}{\texttt{solution\_id}} &  &  &  \\
\href{https://gea.esac.esa.int/archive/documentation/GDR4/Gaia_archive/chap_datamodel/sec_dm_non--single_stars/ssec_dm_nss_two_body_orbit.html#nss_two_body_orbit-source_id}{\texttt{source\_id}} &  &  &  \\
\href{https://gea.esac.esa.int/archive/documentation/GDR4/Gaia_archive/chap_datamodel/sec_dm_non--single_stars/ssec_dm_nss_two_body_orbit.html#nss_two_body_orbit-solution_type}{\texttt{solution\_type}} &  &  &  \\
\href{https://gea.esac.esa.int/archive/documentation/GDR4/Gaia_archive/chap_datamodel/sec_dm_non--single_stars/ssec_dm_nss_two_body_orbit.html#nss_two_body_orbit-bit_index}{\texttt{bit\_index}} &  &  & 262143\tablefootmark{a} \\
\href{https://gea.esac.esa.int/archive/documentation/GDR4/Gaia_archive/chap_datamodel/sec_dm_non--single_stars/ssec_dm_nss_two_body_orbit.html#nss_two_body_orbit-significance}{\texttt{significance}} &  & $a_1/\sigma_{a_1}$ &  \\
\href{https://gea.esac.esa.int/archive/documentation/GDR4/Gaia_archive/chap_datamodel/sec_dm_non--single_stars/ssec_dm_nss_two_body_orbit.html#nss_two_body_orbit-bic}{\texttt{bic}} &  &  &  \\
\href{https://gea.esac.esa.int/archive/documentation/GDR4/Gaia_archive/chap_datamodel/sec_dm_non--single_stars/ssec_dm_nss_two_body_orbit.html#nss_two_body_orbit-flags}{\texttt{flags}} &  &  & {0,1099511627776\tablefootmark{b}} \\
\href{https://gea.esac.esa.int/archive/documentation/GDR4/Gaia_archive/chap_datamodel/sec_dm_non--single_stars/ssec_dm_nss_two_body_orbit.html#nss_two_body_orbit-correlations}{\texttt{correlations}} &  &  &  \\
\href{https://gea.esac.esa.int/archive/documentation/GDR4/Gaia_archive/chap_datamodel/sec_dm_non--single_stars/ssec_dm_nss_two_body_orbit.html#nss_two_body_orbit-astrometric_n_obs_al}{\texttt{astrometric\_n\_obs\_al}} &  &  &  \\
\href{https://gea.esac.esa.int/archive/documentation/GDR4/Gaia_archive/chap_datamodel/sec_dm_non--single_stars/ssec_dm_nss_two_body_orbit.html#nss_two_body_orbit-astrometric_n_good_obs_al}{\texttt{astrometric\_n\_good\_obs\_al}} &  &  &  \\
\href{https://gea.esac.esa.int/archive/documentation/GDR4/Gaia_archive/chap_datamodel/sec_dm_non--single_stars/ssec_dm_nss_two_body_orbit.html#nss_two_body_orbit-ra}{\texttt{ra}} & deg & $\alpha_\star$ &  \\
\href{https://gea.esac.esa.int/archive/documentation/GDR4/Gaia_archive/chap_datamodel/sec_dm_non--single_stars/ssec_dm_nss_two_body_orbit.html#nss_two_body_orbit-ra_error}{\texttt{ra\_error}} & mas & $\sigma_{\alpha_\star}$ &  \\
\href{https://gea.esac.esa.int/archive/documentation/GDR4/Gaia_archive/chap_datamodel/sec_dm_non--single_stars/ssec_dm_nss_two_body_orbit.html#nss_two_body_orbit-dec}{\texttt{dec}} & deg & $\delta$ &  \\
\href{https://gea.esac.esa.int/archive/documentation/GDR4/Gaia_archive/chap_datamodel/sec_dm_non--single_stars/ssec_dm_nss_two_body_orbit.html#nss_two_body_orbit-dec_error}{\texttt{dec\_error}} & mas & $\sigma_\delta$ &  \\
\href{https://gea.esac.esa.int/archive/documentation/GDR4/Gaia_archive/chap_datamodel/sec_dm_non--single_stars/ssec_dm_nss_two_body_orbit.html#nss_two_body_orbit-parallax}{\texttt{parallax}} & mas & $\varpi$ &  \\
\href{https://gea.esac.esa.int/archive/documentation/GDR4/Gaia_archive/chap_datamodel/sec_dm_non--single_stars/ssec_dm_nss_two_body_orbit.html#nss_two_body_orbit-parallax_error}{\texttt{parallax\_error}} & mas & $\sigma_\varpi$ &  \\
\href{https://gea.esac.esa.int/archive/documentation/GDR4/Gaia_archive/chap_datamodel/sec_dm_non--single_stars/ssec_dm_nss_two_body_orbit.html#nss_two_body_orbit-pmra}{\texttt{pmra}} & mas/yr & $\mu_{\alpha^\star}$ &  \\
\href{https://gea.esac.esa.int/archive/documentation/GDR4/Gaia_archive/chap_datamodel/sec_dm_non--single_stars/ssec_dm_nss_two_body_orbit.html#nss_two_body_orbit-pmra_error}{\texttt{pmra\_error}} & mas/yr & $\sigma_{\mu_{\alpha^\star}}$ &  \\
\href{https://gea.esac.esa.int/archive/documentation/GDR4/Gaia_archive/chap_datamodel/sec_dm_non--single_stars/ssec_dm_nss_two_body_orbit.html#nss_two_body_orbit-pmdec}{\texttt{pmdec}} & mas/yr & $\mu_{\delta}$ &  \\
\href{https://gea.esac.esa.int/archive/documentation/GDR4/Gaia_archive/chap_datamodel/sec_dm_non--single_stars/ssec_dm_nss_two_body_orbit.html#nss_two_body_orbit-pmdec_error}{\texttt{pmdec\_error}} & mas/yr & $\sigma_{\mu_{\delta}}$ &  \\
\href{https://gea.esac.esa.int/archive/documentation/GDR4/Gaia_archive/chap_datamodel/sec_dm_non--single_stars/ssec_dm_nss_two_body_orbit.html#nss_two_body_orbit-period}{\texttt{period}} & d & $P$ &  \\
\href{https://gea.esac.esa.int/archive/documentation/GDR4/Gaia_archive/chap_datamodel/sec_dm_non--single_stars/ssec_dm_nss_two_body_orbit.html#nss_two_body_orbit-period_error}{\texttt{period\_error}} & d & $\sigma_P$ &  \\
\href{https://gea.esac.esa.int/archive/documentation/GDR4/Gaia_archive/chap_datamodel/sec_dm_non--single_stars/ssec_dm_nss_two_body_orbit.html#nss_two_body_orbit-t_periastron}{\texttt{t\_periastron}} & d & $T_0$ & ref. J2017.5 \\
\href{https://gea.esac.esa.int/archive/documentation/GDR4/Gaia_archive/chap_datamodel/sec_dm_non--single_stars/ssec_dm_nss_two_body_orbit.html#nss_two_body_orbit-t_periastron_error}{\texttt{t\_periastron\_error}} & d & $\sigma_{T_0}$ &  \\
\href{https://gea.esac.esa.int/archive/documentation/GDR4/Gaia_archive/chap_datamodel/sec_dm_non--single_stars/ssec_dm_nss_two_body_orbit.html#nss_two_body_orbit-eccentricity}{\texttt{eccentricity}} &  & $e$ &  \\
\href{https://gea.esac.esa.int/archive/documentation/GDR4/Gaia_archive/chap_datamodel/sec_dm_non--single_stars/ssec_dm_nss_two_body_orbit.html#nss_two_body_orbit-eccentricity_error}{\texttt{eccentricity\_error}} &  & $\sigma_e$ &  \\
\href{https://gea.esac.esa.int/archive/documentation/GDR4/Gaia_archive/chap_datamodel/sec_dm_non--single_stars/ssec_dm_nss_two_body_orbit.html#nss_two_body_orbit-inclination}{\texttt{inclination}} & deg & $i$ &  \\
\href{https://gea.esac.esa.int/archive/documentation/GDR4/Gaia_archive/chap_datamodel/sec_dm_non--single_stars/ssec_dm_nss_two_body_orbit.html#nss_two_body_orbit-inclination_error}{\texttt{inclination\_error}} & deg & $\sigma_i$ &  \\
\href{https://gea.esac.esa.int/archive/documentation/GDR4/Gaia_archive/chap_datamodel/sec_dm_non--single_stars/ssec_dm_nss_two_body_orbit.html#nss_two_body_orbit-arg_periastron}{\texttt{arg\_periastron}} & deg & $\omega$ &  \\
\href{https://gea.esac.esa.int/archive/documentation/GDR4/Gaia_archive/chap_datamodel/sec_dm_non--single_stars/ssec_dm_nss_two_body_orbit.html#nss_two_body_orbit-arg_periastron_error}{\texttt{arg\_periastron\_error}} & deg & $\sigma_\omega$ &  \\
\href{https://gea.esac.esa.int/archive/documentation/GDR4/Gaia_archive/chap_datamodel/sec_dm_non--single_stars/ssec_dm_nss_two_body_orbit.html#nss_two_body_orbit-pos_ascending_node}{\texttt{pos\_ascending\_node}} & deg & $\Omega$ &  \\
\href{https://gea.esac.esa.int/archive/documentation/GDR4/Gaia_archive/chap_datamodel/sec_dm_non--single_stars/ssec_dm_nss_two_body_orbit.html#nss_two_body_orbit-pos_ascending_node_error}{\texttt{pos\_ascending\_node\_error}} & deg & $\sigma_\Omega$ &  \\
\href{https://gea.esac.esa.int/archive/documentation/GDR4/Gaia_archive/chap_datamodel/sec_dm_non--single_stars/ssec_dm_nss_two_body_orbit.html#nss_two_body_orbit-semi_major_axis}{\texttt{semi\_major\_axis}} & mas & $a_{0,j}$ &  \\
\href{https://gea.esac.esa.int/archive/documentation/GDR4/Gaia_archive/chap_datamodel/sec_dm_non--single_stars/ssec_dm_nss_two_body_orbit.html#nss_two_body_orbit-semi_major_axis_error}{\texttt{semi\_major\_axis\_error}} & mas & $\sigma_{a_{0,j}}$ &  \\
\href{https://gea.esac.esa.int/archive/documentation/GDR4/Gaia_archive/chap_datamodel/sec_dm_non--single_stars/ssec_dm_nss_two_body_orbit.html#nss_two_body_orbit-a_thiele_innes}{\texttt{a\_thiele\_innes}} & mas & $A$ &  \\
\href{https://gea.esac.esa.int/archive/documentation/GDR4/Gaia_archive/chap_datamodel/sec_dm_non--single_stars/ssec_dm_nss_two_body_orbit.html#nss_two_body_orbit-a_thiele_innes_error}{\texttt{a\_thiele\_innes\_error}} & mas & $\sigma_A$ &  \\
\href{https://gea.esac.esa.int/archive/documentation/GDR4/Gaia_archive/chap_datamodel/sec_dm_non--single_stars/ssec_dm_nss_two_body_orbit.html#nss_two_body_orbit-b_thiele_innes}{\texttt{b\_thiele\_innes}} & mas & $B$ &  \\
\href{https://gea.esac.esa.int/archive/documentation/GDR4/Gaia_archive/chap_datamodel/sec_dm_non--single_stars/ssec_dm_nss_two_body_orbit.html#nss_two_body_orbit-b_thiele_innes_error}{\texttt{b\_thiele\_innes\_error}} & mas & $\sigma_B$ &  \\
\href{https://gea.esac.esa.int/archive/documentation/GDR4/Gaia_archive/chap_datamodel/sec_dm_non--single_stars/ssec_dm_nss_two_body_orbit.html#nss_two_body_orbit-f_thiele_innes}{\texttt{f\_thiele\_innes}} & mas & $F$ &  \\
\href{https://gea.esac.esa.int/archive/documentation/GDR4/Gaia_archive/chap_datamodel/sec_dm_non--single_stars/ssec_dm_nss_two_body_orbit.html#nss_two_body_orbit-f_thiele_innes_error}{\texttt{f\_thiele\_innes\_error}} & mas & $\sigma_F$ &  \\
\href{https://gea.esac.esa.int/archive/documentation/GDR4/Gaia_archive/chap_datamodel/sec_dm_non--single_stars/ssec_dm_nss_two_body_orbit.html#nss_two_body_orbit-g_thiele_innes}{\texttt{g\_thiele\_innes}} & mas & $G$ &  \\
\href{https://gea.esac.esa.int/archive/documentation/GDR4/Gaia_archive/chap_datamodel/sec_dm_non--single_stars/ssec_dm_nss_two_body_orbit.html#nss_two_body_orbit-g_thiele_innes_error}{\texttt{g\_thiele\_innes\_error}} & mas & $\sigma_G$ &  \\
\href{https://gea.esac.esa.int/archive/documentation/GDR4/Gaia_archive/chap_datamodel/sec_dm_non--single_stars/ssec_dm_nss_two_body_orbit.html#nss_two_body_orbit-astrometric_jitter}{\texttt{astrometric\_jitter}} & mas & $\sigma_\text{jit}$ &  \\
\href{https://gea.esac.esa.int/archive/documentation/GDR4/Gaia_archive/chap_datamodel/sec_dm_non--single_stars/ssec_dm_nss_two_body_orbit.html#nss_two_body_orbit-astrometric_jitter_error}{\texttt{astrometric\_jitter\_error}} & mas &  &  \\

\href{https://gea.esac.esa.int/archive/documentation/GDR4/Gaia_archive/chap_datamodel/sec_dm_non--single_stars/ssec_dm_nss_two_body_orbit.html#nss_two_body_orbit-rv_used}{\texttt{rv\_used}} &  &  & 0,1,3\tablefootmark{c} \\
\href{https://gea.esac.esa.int/archive/documentation/GDR4/Gaia_archive/chap_datamodel/sec_dm_non--single_stars/ssec_dm_nss_two_body_orbit.html#nss_two_body_orbit-rv_used_in_astrometry}{\texttt{rv\_used\_in\_astrometry}} & km s$^{-1}$ &  &  \\
\hline
\end{tabular}
\tablefoot{
\tablefoottext{a}{This field informs on how to interpret the correlation matrix and is set to 262143 for \typeOrbAlt solutions.}
\tablefoottext{b}{The non-zero flag value corresponds to bit-index 40, which indicates that occurrences of infinite variance were replaced by a fixed value in the correlation matrix.}
\tablefoottext{c}{This field indicates whether perspective acceleration effects were corrected for.}}
\end{tiny}
\end{table}

\begin{table*}[t]
\caption{\gdr{4} source identifiers of solutions that were discarded by filtering on $\Delta \nu_{1,best}$.}
\label{tab:source_ids}
\centering
\begin{tabular}{rrrrr}
\hline\hline
\multicolumn{5}{c}{source\_id} \\
\hline
3423933600364025984 & 3895214421811783040 & 3850561674059078272 & 2438834747389371008 & 638676244099846400 \\
3731158147257367424 & 6082693389396046336 & 89906520343072000 & 959427352408970240 & 6109486185661115904 \\
228361147685271296 & 4142016913519679360 & 3807937319101754112 & 811174736439695232 & 4038318261054205824 \\
2385581310447304448 & 3903816485391822592 & 939169129838317440 & 2506789415004253568 & 4548845325427355008 \\
650345086129920640 & 6150153684791334784 & 1196653484390152832 & 4547868581144231680 & 2458737836293170048 \\
3985047545456905088 & 4979767262613357568 & 3348560429008875776 & 3313173957234728576 & 4166491118945325056 \\
4268336853797666304 & 1003752587430126464 & 4259745029444012288 & 125081890181312768 & 1515952176488266496 \\
1000904714873928576 & 3325745910633437568 & 364622695999065984 & 1196653484390152704 & 1754430373040023168 \\
2370278827305204608 & 1042950073879881600 & 6679053481090632192 & 3016949994110865536 & 2788930146006468352 \\
4231895465035305088 & 173711807712988160 & 4004906065486348928 & 5457654147488781952 & 6184614578232095488 \\
5352241498165829760 & 4061947594936954112 & 1937658007215625728 & 4736760967940373632 & 6138274831747033216 \\
943441488430224256 & 5457654151785940224 & 6353376831270492800 & 321927800499741312 & 5139259842355776256 \\
1372399457330033536 & 5678116055742953216 & 3890635333838090496 & 3715500448842312064 & 3053986768423468288 \\
110085341852050688 & 5941762180871538432 & 4127088848458281088 & 6102470889152183680 & 5712775445390953088 \\
6504177462361301120 & 3523321827945248384 & 4076951766757824000 & 4052460699321805568 & 798068940086479104 \\
5726415887862017408 & 6825369955866955008 & 5381006955700083328 & 4249723938705275648 & 1442133405342581760 \\
2571309955621962240 & 47558756985619072 & 2959046413256829312 & 1835720050850855680 & 704967037090946688 \\
2897771248715297408 & 1896859253876368128 & 313822819254016512 & 5776703735786435584 & 2834089871696715904 \\
3313527106627754112 & 4703336879609379584 & 3968543802915918464 & 6138274836044028032 & 148223036532738560 \\
1521042399928570880 & 5633856422052804608 & 5043730973601672320 & 3422656453180918784 & 1308686155817944320 \\
3293789326722359808 & 4438299361218753792 & 4052791961592806400 & 275125331420061568 & 106051542927008128 \\
6300374048620275072 & 4107752493414673920 & 4109211579708467072 & 3773783253832749696 & 3115107829528982144 \\
744753307721253248 & 4111202967065578112 & 3489338019474046720 & 3729467648128607488 & 3846486712168653440 \\
2406223236804725760 & 5957092912015826560 & 4048037707717866880 & 329378847204388224 & 5836315614171904128 \\
4041066700858833280 & 3046996348367935744 & 4048769771982884480 & 22032258810596352 & 4059243208737931392 \\
5133120238147326464 & 33141999176254080 & 5998675582756950272 & 4035320515685273344 & 2570041673250359680 \\
1250935033419277824 & 4042942704059694720 & 5449958291946286336 & 5173902189571919872 & 749624354687020928 \\
2465351295654568320 & 5760189723970019072 & 1966944805098313472 & 4096782150501094528 & 4115084621026456704 \\
700595069619403776 & 3684642758088150784 & 5977461467973647104 & 5891286007184847488 & 557239850236271616 \\
3851094731040943360 & 6134500521871148544 & 2589701933292106240 & 4066428998153204608 & 5892681253075109376 \\
6748794266689574784 & 3853211668882311040 & 2426943430350991616 & 2521974770096561920 & 1030087334023113856 \\
3577577023060683648 & 131483276941461888 & 693939931894008064 & 6009557827283071104 & 680446793919980544 \\
1715055487257379968 & 3379398504648575872 & 1071565482466790912 & 1558280621082551296 & 4096520775968388096 \\
6076240836702119552 & 4387171623850187264 & 6216053017285729152 & 358011366943014016 & 4313121611742403968 \\
4515265965460372096 & 5998745534881123456 & 2699813830925485312 & 3099960098350618240 & 6697151751720158080 \\
4114008611475166464 & 5874738460293979904 & 4661333302135302656 & 5702323492152785536 & 6570729767318384896 \\
1037735055868697344 & 6761496684035652608 & 2426456862096115584 & 4116477667927563392 & 3856070261674033792 \\
2069603800593460224 & 4852547754323899264 & 5877067569488749824 & 3146909451016903680 & 6411664897598821888 \\
2805045756653326080 & 3882571137603615616 & 3679087681748320384 & 1807978547821296896 & 6901032818470099200 \\
3030977013710528768 & 488845038671069184 & 6762023831133489024 & 2461633365804530816 & 5860535553196340096 \\
176061159122789632 & 5022972468946212352 & 5525166502194977408 & 3969780311109655680 & 3346408929570309120 \\
4029897827346697984 & 5958027737408908032 & 5823272279495960192 & 5010687488089693184 & 6768668179881479424 \\
6171547501007867648 & 6828003153070583040 & 5811768948314582144 & 4529850162553126784 & 4070503994477694592 \\
6615581354876273280 & 6033603837358626304 & 4651402989769752192 & 5907148867609108224 & 5696829095118895488 \\
2750662262276210560 & 190045607000694016 & 5931141310908753664 & 366703693552410496 & 2381350393999080576 \\
4443358282937010688 & 2880923878719382656 & 226779225329947392 & 3967361694768182400 & 160658203804608768 \\
1781063087283857664 & 6888147366826698496 & 5932572252214350720 & 5950352184198980608 & 3138804160534756096 \\
868881062326071296 & 4252019585963721216 & 3906732836906300288 & 4109830879669064064 & 2684512722170773632 \\
6735373696489936896 & 3159231231153673728 & 63781127637137152 & 3723801761633143552 & 3960124193836508288 \\
6884135278959054720 & 6371557530916646272 & 606270440974143360 & 1619631553142673664 & 2913765672571405440 \\
4003117194426649344 & 3429811250223958912 & 2741880600344871808 & 4522375991742826752 & 1750317374917984384 \\
6006429235667604096 & 4148860724918152320 & 3639984066101918976 & 2373200676375375104 & 3310651918079415296 \\
3835575669874492928 & 3250243512297702016 & 2661015540211306624 & 6439209141342705536 & 5414458566187395840 \\
6176913289551271552 & 4117869443530897408 & 689004018040211072 & 3782733690800270720 & 4117354116130076160 \\
101283991789480192 & 5079928648732827264 & 6003265837643309824 & 3368298002757230336 & 480393402024898432 \\
1461347955152408832 & 4036537297066581760 & 5091491594048758400 & 6456916226352792320 & 4105145723152052608 \\
6228559481012187392 & 6075027731770280960 & 102394910850317952 & 334583763451398528 & 2567666728133914368 \\
2721033962961056384 & 2298839158800911616 & 6144511953192701440 & 5037514227482182016 & 3514351977727391872 \\
2564684573427931520 & 2596647651324253312 & 4131710783012130304 & 1244946371540479616 & 3895148348033828736 \\
243505992641220224 & 3136168493722306304 & 810952158347151488 & 3518755758018029824 & 5873780682574845184 \\
\hline
\end{tabular}
\end{table*}

\begin{figure*}[ht]
\centering
  \includegraphics[width=0.8\textwidth]{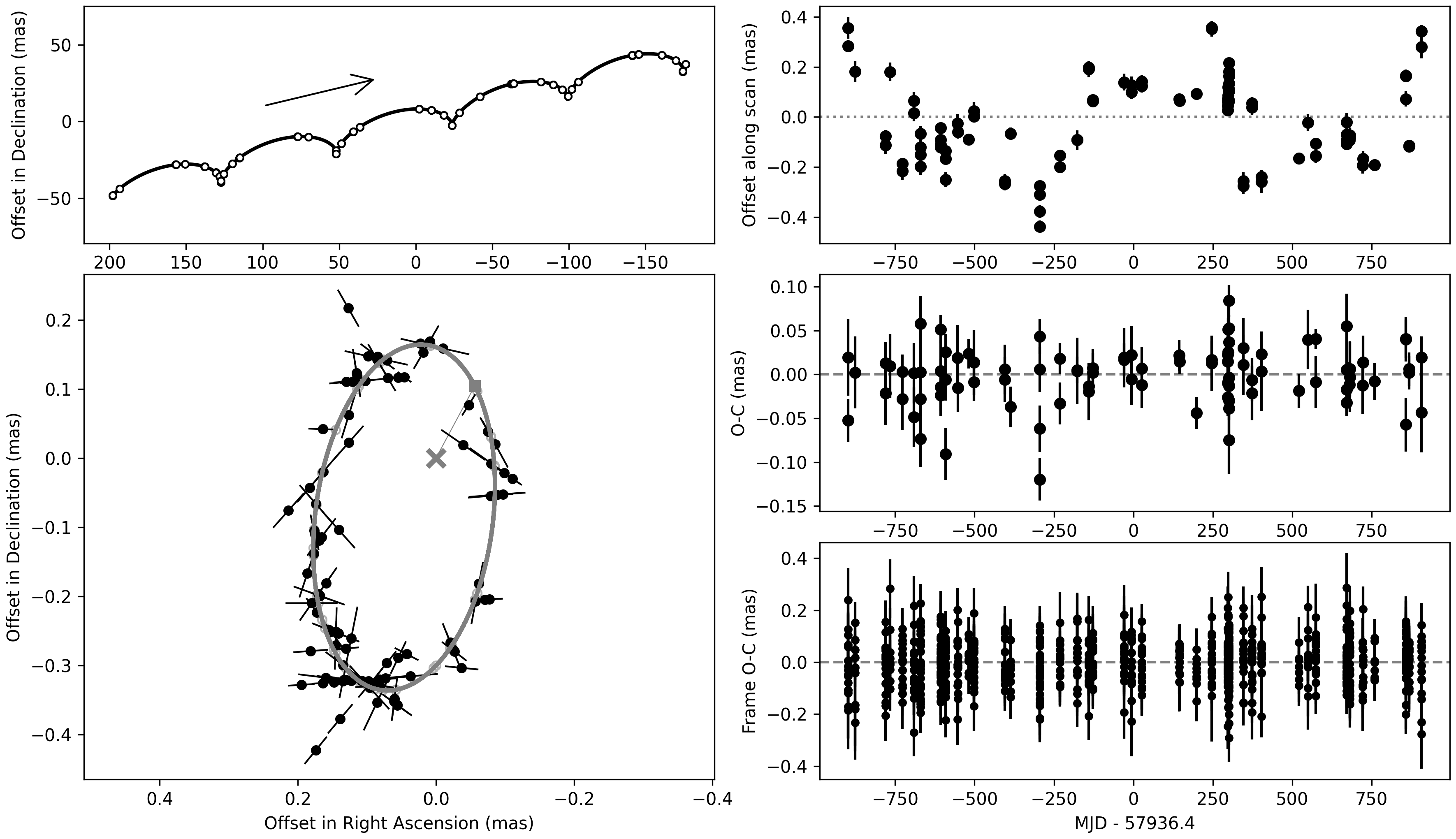}                 
\caption{\gdr{4} astrometric orbit of Gaia-4 i.e.\ \gdr{4} 1457486023639239296 (left bottom panel). The orbit \nssSolutionType is \typeoa and the period is 581 d. The single-Keplerian signal corresponds to the known \gdr{3} exoplanet Gaia-4 b. North is up and East is left. The sky-projected orbit model about the system barycentre marked with an "x" is shown in grey and astrometric normal-points after subtraction of parallax and proper motion are shown in black. Only one-dimensional ("along-scan") astrometry was used, therefore the shown offsets are projected along \gaia's instantaneous scan angle, whose orientation is also indicated by the error-bars. The star's modelled parallax and proper motion are shown in the top-left panel by the solid curve, where open circles indicate the times when the star crossed the \gaia field-of-view. The arrow indicates the direction of motion. The top-right panel shows the normal points after subtraction of the parallax and proper motion as a function of time. 
The middle-right and bottom-right panel show the post-fit residual normal-points and individual CCD-transit data, respectively. This figure was generated on the basis of the orbital solution and \ea from the \gdr{4} archive. For this visualisation, normal-points are computed at every FoV transit of the star from the $\sim$9 individual CCD transits but do not necessarily correspond to the FoV-combined data (Sect.\ \ref{sec:preprocessing}).}
\label{fig:orbit_1d_summary_DR4_1457486023639239296_companion0}
\end{figure*} 

\begin{figure*}[ht]
\centering
  \includegraphics[width=0.8\textwidth]{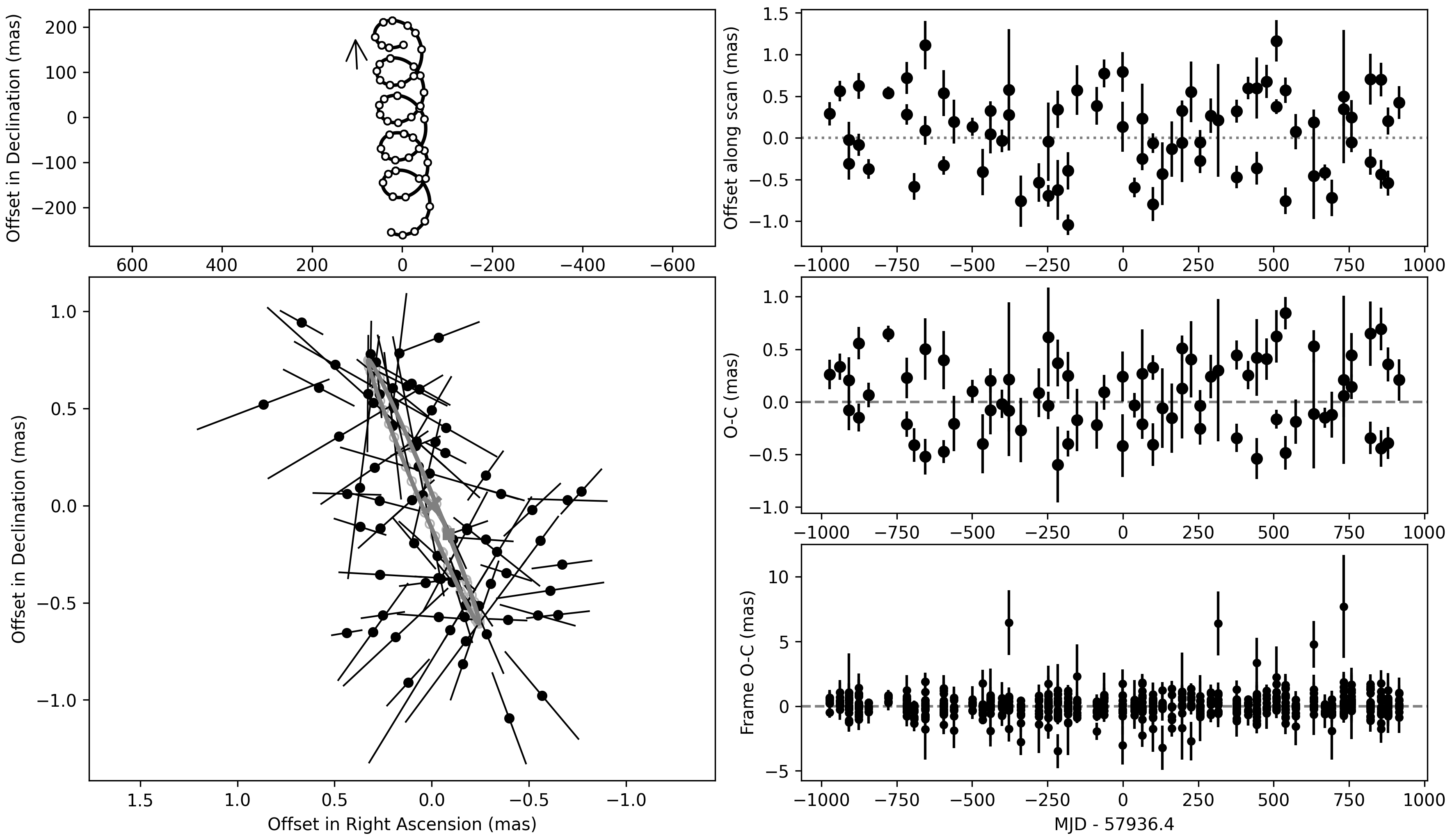}                 
\caption{\gdr{4} astrometric orbit of the very bright star \object{$\beta$ Pic} i.e.\ \gdr{4} 4792774797545800832 (left bottom panel). The orbit \nssSolutionType is \typeoa and the period is 1313 d. The dominating single-Keplerian signal corresponds to planet `c` in this system. The panels show the same as Fig.\ \ref{fig:orbit_1d_summary_DR4_1457486023639239296_companion0}.}
\label{fig:orbit_1d_summary_DR4_4792774797545800832_companion0}
\end{figure*} 
\begin{figure*}[ht]
\centering
  \includegraphics[width=0.8\textwidth]{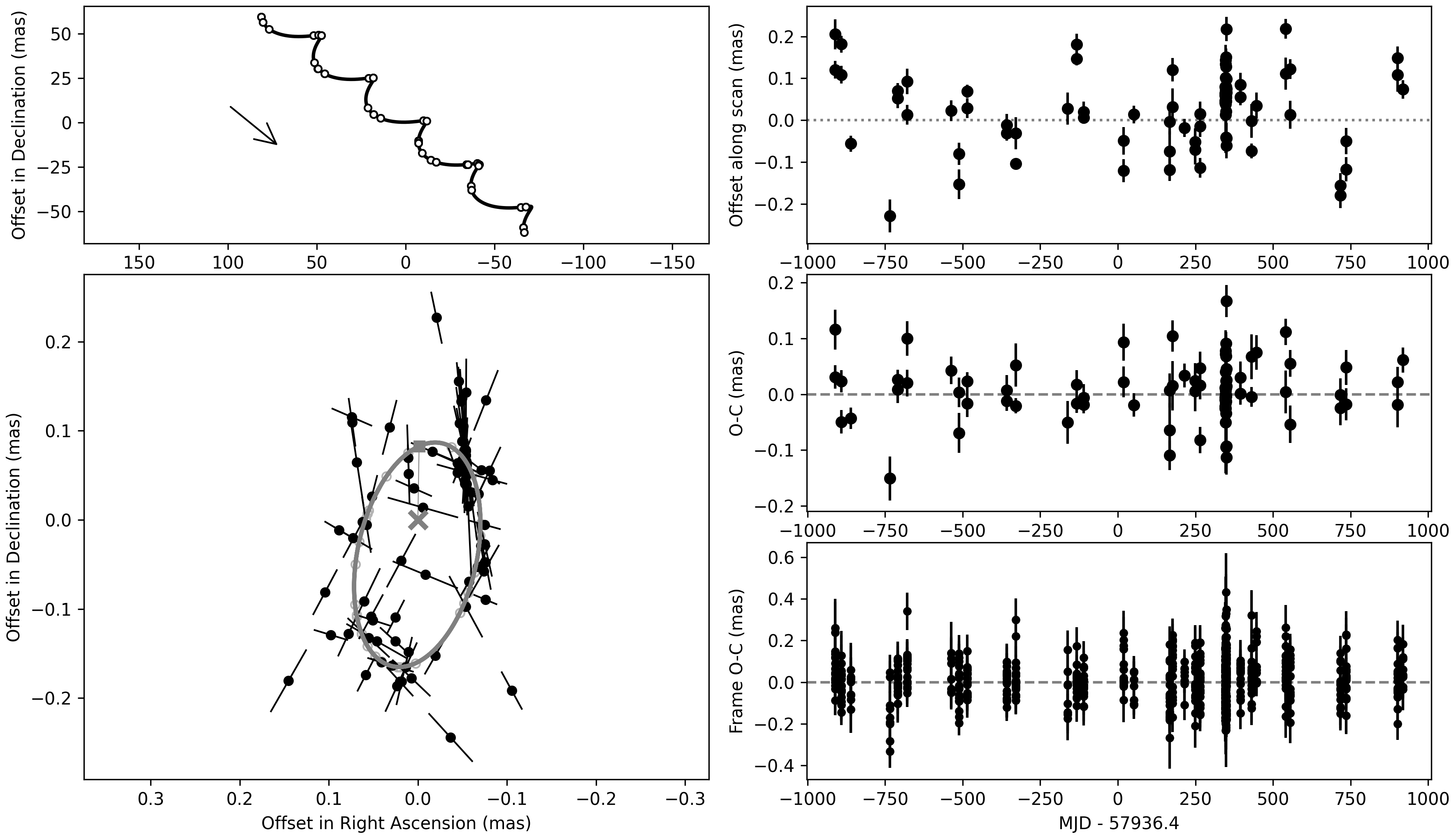}                 
\caption{\gdr{4} astrometric orbit of \object{PDS 70} i.e.\ \gdr{4} 6110141563309613056 ($G\simeq11.7$\,mag, left bottom panel). The orbit \nssSolutionType is \typeoa and the period is 852 d. The panels show the same as Fig.\ \ref{fig:orbit_1d_summary_DR4_1457486023639239296_companion0}.}
\label{fig:orbit_1d_summary_DR4_6110141563309613056_companion0}
\end{figure*} 

\end{appendix}

\end{document}